\documentclass{ws-mpla}
\usepackage[super]{cite}
\usepackage{graphicx}
\usepackage{epsfig}
\usepackage{epstopdf}
\usepackage{amsfonts}
\usepackage{amssymb}
\usepackage{amsbsy}
\usepackage{amsmath}
\usepackage{mathrsfs}
\usepackage{latexsym}
\usepackage[sort&compress]{natbib}
\usepackage{bm}
\usepackage{color}
\usepackage[normalem]{ulem}
\usepackage{braket}
\usepackage{slashed}
\usepackage{pgfplots}
\numberwithin{equation}{section}

\usepackage{tikz}
\usetikzlibrary{shapes,arrows,shadows}
\begin{document}

\markboth{Susobhan Mandal}
{Spontaneous axial symmetry breaking of relativistic massless fermions at finite temperature and density}

%%%%%%%%%%%%%%%%%%%%% Publisher's Area please ignore %%%%%%%%%%%%%%
\catchline{}{}{}{}{}
%%%%%%%%%%%%%%%%%%%%%%%%%%%%%%%%%%%%%%%%%%%%%%%%%%%%%%%%%%%%%%%%%%%

\title{Spontaneous axial symmetry breaking of relativistic massless fermions in $3 + 1$ dimensions at finite temperature and density}

\author{Susobhan Mandal}

\address{Department of Physics, 
Indian Institute of Science Education and Research Tirupati,\\
Tirupati -  517507, India\\
sm12ms085@gmail.com}

\maketitle

\pub{Received (Day Month Year)}{Revised (Day Month Year)}

\begin{abstract}
In the present article, we show the axial symmetry breaking of an interacting fermionic system within relativistic mean field theory at finite temperature and density. This symmetry breaking leads to a spontaneous imbalance between the number of left- and right-chiral degrees of freedom. This essentially implies that the system favours an overall non-zero net chirality. We also discuss the origin of this particular symmetry breaking in thermal equilibrium using Fujikawa's method. Moreover, we have also shown that below a critical temperature, the axial symmetry is restored in the system. Further, we have also computed some of the thermodynamic observables of this system, namely, pressure, energy density, entropic density and speed of sound inside this matter. Furthermore, we have also discussed on the possibility of vector condensation. Within the framework of quantum hadrodynamics, this is one of the simple models which describes a second-order phase transition.

\end{abstract}

\ccode{PACS Nos.: 26.60.-c; 97.60.Jd}

\section{Introduction}

In the framework of quantum hadrodynamics (QHD) \cite{Serot:1992ti, Serot:1997xg, Chanfray:2000ha}, the $\sigma - \omega$ model \cite{PhysRevC.44.1181, Khvorostukhin:2006ih, Sumiyoshi:1995dvq, Bodmer:1991hz, Manka:2000ih} is a well-known model which is often used to describe the nuclear matter contained within the neutron stars \cite{Belvedere:2012uc, Walecka:1974qa, Ring:1996qi, Baym:1971ax, Loan:2011aj}. In the present article, we consider a relativistic massless fermionic system at finite temperature and density which is interacted with a pseudo-vector meson. Within relativistic mean-field theory, we then show the existence of spontaneous axial symmetry breaking \cite{hooft1980naturalness, stern1998two, alexandru2013spontaneous, serot1992chiral, chanfray2001chiral, zschiesche2007chiral} using the relativistic mean-field approach often used in the neutron star literature \cite{Alford:2022bpp, Bednarek:2000pi, Fattoyev:2010rx, Lattimer:2004pg, Lattimer:2000nx, Mueller:1996pm, Shen:2002qg}. Following the above approach, we have shown the existence of net non-zero chirality of the system above a critical temperature which depends on the couplings $g_{\omega}, m_{\omega}, \zeta$, and the chemical potential of the field theory. By computing a few thermodynamic observables, namely, pressure, energy density, entropic density and specific heat capacity inside this matter, we are able to show that there exists a second-order phase transition near the critical temperature. Within the above-mentioned framework, we are also able to show the possibility of vector-condensation \cite{sannino2002general, sannino2002relativistic, sannino2003review, hands1991magnetic, brauner2016vector, sannino2002vector} which breaks the Lorentz symmetry due to a preferred direction chosen by the system for the pseudo-vector field. Within the framework of QHD, this is one simple model describing a second-order phase transition which might be relevant for describing the relativistic nuclear matter inside the neutron star. 

\section{Axial vector model}

The model that we consider in $3 + 1$ dimension is described by the following action
\begin{equation}\label{Eq. 1}
\begin{split}
S & = \int d^{4}x \Big[\bar{\psi}i\gamma^{\mu}\partial_{\mu}\psi - \frac{1}{4}\omega_{\mu\nu}
\omega^{\mu\nu} + \frac{1}{2}m_{\omega}^{2}\omega_{\mu}\omega^{\mu} - g_{\omega}\omega_{\mu}
\bar{\psi}\gamma^{\mu}\gamma_{5}\psi - \frac{\zeta g_{\omega}^{4}}{4!}(\omega_{\mu}\omega^{\mu})^{2}\Big],
\end{split}
\end{equation}
where $\omega_{\mu\nu} = \partial_{\mu}\omega_{\nu} - \partial_{\nu}\omega_{\mu}$, $\gamma_{5}
= \frac{i}{4!}\epsilon^{\mu\nu\rho\sigma}\gamma_{\mu}\gamma_{\nu}\gamma_{\rho}\gamma_{\sigma}$,
and $\gamma^{\mu}$s satisfy the Clifford algebra $\{\gamma^{\mu}, \gamma^{\nu}\} = 2\eta^{\mu\nu}
\mathbf{1}$. Here $g_{\omega}$ is the coupling constant between the fermions and pseudo-vector 
meson and $m_{\omega}$ is the mass of the pseudo-vector mesons. 

In QHD, the coupling strengths of interactions are not necessarily weak. In other words, a 
potential perturbation series will diverge unless an appropriate resummation method is applied 
but application of such a method is often not feasible. Further, any approximation method that 
one employs is required to be accurate for both lower and higher baryon number densities. In
this context, such aims are usually achieved by using the so-called relativistic mean field 
(RMF) approximation. In the RMF approximation, one replaces the meson field operators by their 
thermal expectation values which are then treated as the classical fields. On the other hand, 
the vacuum expectation values of the kinetic terms and the spatial components $\langle\hat{\omega}
^{i}\rangle$ vanish as these expectation values within the box should be both uniform and stationary 
to ensure local thermodynamical equilibrium. In summary, for the meson field, the RMF approximation 
leads to
\begin{equation}\label{Eq. 2}
\hat{\omega}_{\mu} \rightarrow \langle\hat{\omega}_{0}\rangle\delta_{\mu}^{0}.
\end{equation}
Defining $\bar{\omega} = \langle\hat{\omega}_{0}\rangle$, the RMF action reduces to the following 
form
\begin{equation}\label{Eq. 3}
S = \int d^{4}x \Big[\bar{\psi}i\gamma^{\mu}\partial_{\mu}\psi + \frac{1}{2}m_{\omega}^{2}
\bar{\omega}^{2} - g_{\omega}\bar{\omega}\bar{\psi}\gamma^{0}\gamma_{5}\psi - \frac{\zeta 
g_{\omega}^{4}}{4!}\bar{\omega}^{4}\Big].
\end{equation}

\section{Partition function}

We follow the approach of thermal quantum field theory \cite{Bellac:2011kqa, Laine:2016hma, Kapusta:2006pm, Das:1997gg} to derive the equation of state for this model. The corresponding grand canonical partition function can be written as
\begin{equation}\label{Eq. 4}
\mathcal{Z} = \text{Tr}[e^{-\beta(\hat{H} - \mu\hat{n})}] ~,
\end{equation}
where $\mu$ is the chemical potential of the constituent fermions with $\hat{n}$ being its 
number operator. Further, $\hat{H}$ is the Hamiltonian operator of the system and $\beta = 
1 /(k_{B}T)$ with $k_{B}$ and $T$ being the Boltzmann constant and the temperature, respectively. 
In the functional integral approach, using the coherent states of fermions \cite{Laine:2016hma, Kapusta:2006pm}, the partition function (\ref{Eq. 4}) becomes
\begin{equation}\label{Eq. 5}
\mathcal{Z} = \int\mathcal{D}\bar{\psi}\mathcal{D}\psi \ e^{-S^{\beta}} ~,
\end{equation}
where the Euclidean action is defined as $S^{\beta} = \int_{0}^{\beta}d\tau\int d^{3}x 
(\mathcal{L}^{E} - \mu \bar{\psi}\gamma^{0}\psi)$ and the Euclidean Lagrangian density is 
obtained through the Wick rotation  $\mathcal{L}^{E} = -\mathcal{L}(t\rightarrow -i\tau)$. 
In the expression (\ref{Eq. 5}), the standard Minkowskian measure is used for spinor field. 
We can split the partition function (\ref{Eq. 5}) as
\begin{equation}\label{Eq. 6}
\log\mathcal{Z} = \beta V \mathcal{L}_{\omega} + \log\mathcal{Z}_{\psi} ~,
\end{equation}
where $V$ is the volume of the box. The partition function involving the spinor can be expressed 
as $\mathcal{Z}_{\psi} = \int\mathcal{D}\bar{\psi}\mathcal{D}\psi \, e^{-S^{\beta}_{\psi}}$ where 
\begin{equation} \label{Eq. 7}
\begin{split}
S^{\beta}_{\psi} & = \int_{0}^{\beta}d\tau\int d^{3}x \bar{\psi}\big[\gamma^{0}(\partial_{\tau}
 - \mu) + (i\gamma^{k}\partial_{k}) + g_{\omega}\bar{\omega}\gamma^{0}\gamma^{5}\big]\psi ~.
\end{split}
\end{equation}
In order to obtain the simplified expression for the partition function, we are now going 
to use the chiral basis defined as follows
\begin{equation}\label{eq. 8}
\psi_{R} = \left(\frac{\mathbf{1} + \gamma_{5}}{2}\right)\psi, \ \psi_{L} = \left(
\frac{\mathbf{1} - \gamma_{5}}{2}\right)\psi,
\end{equation}
which also implies
\begin{equation}\label{eq. 9}
\bar{\psi}_{R} = \bar{\psi}\left(\frac{\mathbf{1} - \gamma_{5}}{2}\right), \ \bar{\psi}
_{L} = \bar{\psi}\left(\frac{\mathbf{1} + \gamma_{5}}{2}\right),
\end{equation}
as $\{\gamma^{\mu}, \gamma_{5}\} = 0$. With this, we may now express the Euclidean action
in (\ref{Eq. 7}) as
\begin{equation}\label{eq. 10}
\begin{split}
S^{\beta}_{\psi} & = \int_{0}^{\beta}d\tau\int d^{3}x \Big[\bar{\psi}_{R} \big[\gamma^{0}
(\partial_{\tau} - \mu) + i\gamma^{k}\partial_{k} + g_{\omega}\bar{\omega}\gamma^{0}\big]
\psi_{R}\\ 
 & + \bar{\psi}_{L}\big[\gamma^{0}(\partial_{\tau} - \mu) + i\gamma^{k}\partial_{k}
 - g_{\omega}\bar{\omega}\gamma^{0}\big]\psi_{L}\Big] ~.
\end{split}
\end{equation}
The above action can also be expressed effectively as
\begin{equation}\label{eq. 11}
\begin{split}
S^{\beta}_{\psi} & = \int_{0}^{\beta}d\tau\int d^{3}x \Big[\bar{\psi}_{R}\big[\gamma^{0}
(\partial_{\tau} - \mu_{R}) + i\gamma^{k}\partial_{k}\big]\psi_{R}
 + \bar{\psi}_{L}\big[\gamma^{0}(\partial_{\tau} - \mu_{L}) + i\gamma^{k}\partial_{k}
 \big]\psi_{L}\Big],
\end{split}
\end{equation}
where
\begin{equation}\label{eq. 12}
\mu_{R} = \mu - g_{\omega}\bar{\omega}, \ \mu_{L} = \mu + g_{\omega}\bar{\omega}.
\end{equation}
In order to evaluate the partition function, it is convenient to define the Fourier 
transformation of the spinor fields as
\begin{equation}\label{Eq. 13}
\psi_{I}(\tau, \vec{x}) = \frac{1}{\sqrt{V}} \sum_{l, \vec{k}}e^{-i(\omega_l \tau + 
\vec{k}\cdot\vec{x})} \tilde{\psi}_I(l,\vec{k})  ~,
\end{equation}
where $\omega_{l} = (2l+1) \pi \beta^{-1}$, with integers $l$, are the Matsubara 
frequencies for fermions arising due to the anti-periodic boundary condition $\psi
(\tau + \beta, \vec{x}) = - \psi(\tau, \vec{x})$ corresponding to the equilibrium 
temperature $T$.

\section{Partition function computation}
Defining the action in terms of the following basis
\begin{equation}\label{Eq. 14}
\Psi = \begin{bmatrix}
\psi_{R}\\
\psi_{L}
\end{bmatrix}, \ \bar{\Psi} = \begin{bmatrix}
\bar{\psi}_{R} & \bar{\psi}_{L}
\end{bmatrix}
\end{equation}
we may write the quadratic form of the Euclidean Lagrangian as
\begin{equation}\label{Eq. 15}
\mathcal{L}_{E} = \bar{\Psi}M\Psi,
\end{equation}
where
\begin{equation}\label{Eq. 16}
M = \begin{bmatrix}
\gamma^{0}(\partial_{\tau} - \mu_{R}) + i\gamma^{k}\partial_{k} & 0\\
0 & \gamma^{0}(\partial_{\tau} - \mu_{L}) + i\gamma^{k}\partial_{k}
\end{bmatrix}.
\end{equation}
The determinant of the matrix $M$ can be expressed as
\begin{equation}\label{Eq. 17}
\text{det}[M] = \text{det}\Big[\{\gamma^{0}(\partial_{\tau} - \mu_{R}) + i\gamma^{k}
\partial_{k}\}\{\gamma^{0}(\partial_{\tau} - \mu_{L}) + i\gamma^{k}\partial_{k}\}\Big]
\end{equation}
which in Fourier basis can be expressed as
\begin{equation}\label{Eq. 18}
\begin{split}
\text{det}[M] & = \text{det}\Big[\begin{bmatrix}
(i\omega_{n} - \mu_{R}) & \vec{\sigma}.\vec{k}\\
-\vec{\sigma}.\vec{k} & -(i\omega_{n} - \mu_{R})
\end{bmatrix}
 \begin{bmatrix}
(i\omega_{n} - \mu_{L}) & \vec{\sigma}.\vec{k}\\
-\vec{\sigma}.\vec{k} & -(i\omega_{n} - \mu_{L})
\end{bmatrix}\Big]\\
 = \text{det} & \Bigg[\Big[(i\omega_{n})^{2} - 2i\omega_{n}\mu + \mu^{2} - \left(k - \frac{\mu_{L} - \mu_{R}}{2}\right)^{2}\Big]\\
 & \times \Big[(i\omega_{n})^{2} - 2i\omega_{n}\mu + \mu^{2} - \left(k + \frac{\mu_{L} - \mu_{R}}{2}\right)^{2}\Big]\Bigg]\mathbf{1}_{2}.
\end{split}
\end{equation}
Defining $\Delta\mu = \frac{\mu_{L} - \mu_{R}}{2} = g_{\omega}\bar{\omega}$, we can see the above expression can be expressed
as
\begin{equation}\label{Eq. 19}
\text{det}[M] = \text{det}\Bigg[\{(i\omega_{n} - \mu_{L})^{2} - k^{2}\}\{(i\omega_{n} - \mu_{R})^{2} 
- k^{2}\}\Bigg]\mathbf{1}_{2}.
\end{equation}
With this we can write the 
\begin{equation}\label{Eq. 20}
\begin{split}
\frac{1}{\beta V}\log\mathcal{Z}_{\psi} & = \frac{1}{\beta V}\log\mathcal{Z}_{R}
 + \frac{1}{\beta V}\log\mathcal{Z}_{L}\\
 & = \frac{1}{2}\Big[\frac{\mu_{R}^{4}}{12\pi^{2}} + \frac{7\pi^{2}T^{4}}{90}
 + \frac{\mu_{R}^{2}T^{2}}{6} + \frac{\mu_{L}^{4}}{12\pi^{2}} + \frac{\mu_{L}^{2}
 T^{2}}{6}\Big].
\end{split}
\end{equation}
Therefore, the total partition function can be expressed as
\begin{equation}\label{Eq. 21}
\begin{split}
\frac{1}{\beta V}\log\mathcal{Z} & = \frac{1}{2}\Big[\frac{\mu_{R}^{4}}{12\pi^{2}} 
 + \frac{\mu_{R}^{2}T^{2}}{6} + \frac{\mu_{L}^{4}}{12\pi^{2}} + \frac{\mu_{L}^{2}T^{2}}{6}
 + \frac{7\pi^{2}T^{4}}{90} + m_{\omega}^{2}\bar{\omega}^{2} - \frac{\zeta g_{\omega}^{4}}
 {12}\bar{\omega}^{4}\Big].
\end{split}
\end{equation}
On the other hand, the free-energy density can be expressed as
\begin{equation}\label{Eq. 22}
\begin{split}
f & = - \frac{1}{\beta V}\log\mathcal{Z} = - \frac{1}{2}\Big[\frac{\mu_{R}^{4}}{12\pi^{2}} 
 + \frac{\mu_{R}^{2}T^{2}}{6} + \frac{\mu_{L}^{4}}{12\pi^{2}} + \frac{\mu_{L}^{2}T^{2}}{6}
 + \frac{7\pi^{2}T^{4}}{90} + m_{\omega}^{2}\bar{\omega}^{2} - \frac{\zeta g_{\omega}^{4}}
 {12}\bar{\omega}^{4}\Big]\\
 & = - \Big[\frac{\mu^{4}}{12\pi^{2}} + \frac{\mu^{2}}{2\pi^{2}}(g_{\omega}\bar{\omega})^{2}
 + \frac{(g_{\omega}\bar{\omega})^{4}}{12\pi^{2}} + \frac{\mu^{2}T^{2}}{6} + \frac{T^{2}}{6}
 (g_{\omega}\bar{\omega})^{2}
 + \frac{7\pi^{2}T^{4}}{180} + \frac{m_{\omega}^{2}\bar{\omega}^{2}}{2} - \frac{\zeta 
 g_{\omega}^{4}}{24}\bar{\omega}^{4}\Big].
\end{split}
\end{equation}
From the above expression, it is obvious that the spontaneous symmetry breaking can only takes place in the system if $\zeta > \frac{2}{\pi^{2}}$.

\section{Mean-Field Equation and Stability Analysis}
Here our objective is to determine the mean-field solutions by minimizing the free-energy density with 
respect to $\bar{\omega}$, subject to the number-density constraint, and to identify the stable solutions
satisfying $\frac{\partial^{2}f}{\partial\bar{\omega}^{2}}>0$. 
\subsection{Expressing the chemical potential in terms of the mean field}
For convenience, we introduce
\begin{equation}
x = g_{\omega}\bar{\omega}, \qquad y = x^{2} = g_{\omega}^{2}\bar{\omega}^{2}.
\label{eq:definitions}
\end{equation}
The number-density equation becomes
\begin{equation}
n = \frac{\mu^{3}}{3\pi^{2}} + \frac{\mu y}{\pi^{2}} + \frac{\mu T^{2}}{3}.
\end{equation}
Multiplying both sides by $3\pi^{2}$, we obtain
\begin{equation}
\mu^{3} + (3y + \pi^{2}T^{2})\mu - 3\pi^{2}n=0.
\label{eq:cubic_mu}
\end{equation}
This is a depressed cubic equation of the form $\mu^{3} + p\mu + q=0$, where
\begin{equation}
p=3y+\pi^{2}T^{2}, \qquad q=-3\pi^{2}n.
\end{equation}
Using Cardano's formula, the real solution is
\begin{align}
\mu(n,T,y) ={}& \sqrt[3]{\frac{3\pi^{2}n}{2} + \sqrt{\frac{9\pi^{4}n^{2}}{4}
+ \frac{(3y+\pi^{2}T^{2})^{3}}{27}}}\nonumber\\
&+ \sqrt[3]{\frac{3\pi^{2}n}{2} - \sqrt{\frac{9\pi^{4}n^{2}}{4}
+ \frac{(3y+\pi^{2}T^{2})^{3}}{27}}}.
\label{eq:mu_solution}
\end{align}
Thus, the chemical potential is determined implicitly as a function of $n$, $T$, and $y$.

Using the definition $y=g_{\omega}^{2}\bar{\omega}^{2}$, we can rewrite the free-energy density 
as $f = -F$, where
\begin{align}
F={}& \frac{\mu^{4}}{12\pi^{2}} + \frac{\mu^{2}y}{2\pi^{2}} + \frac{y^{2}}{12\pi^{2}}
+ \frac{\mu^{2}T^{2}}{6} + \frac{yT^{2}}{6} + \frac{7\pi^{2}T^{4}}{180} 
+ \frac{m_{\omega}^{2}}{2g_{\omega}^{2}}y - \frac{\zeta}{24}y^{2}.
\label{eq:F_definition}
\end{align}
Here, $\mu=\mu(n,T,y)$ is determined by Eq.~(\ref{eq:cubic_mu}). For notational convenience, we 
further define
\begin{equation}
c = \frac{\pi^{2}T^{2}}{3}, \qquad D = \mu^{2}+y+c.
\label{eq:D_definition}
\end{equation}
Since the number density and temperature are fixed, differentiating Eq.~(\ref{eq:cubic_mu}) with 
respect to $y$ gives
\begin{equation}
3\mu^{2}\frac{d\mu}{dy} + 3\mu + (3y + \pi^{2}T^{2})\frac{d\mu}{dy}=0.
\end{equation}
Collecting the terms proportional to $d\mu/dy$, we obtain
\begin{equation}
\left[3\mu^{2} + 3y + \pi^{2}T^{2}\right]\frac{d\mu}{dy} = -3\mu.
\end{equation}
Therefore, we obtain
\begin{equation}
\frac{d\mu}{dy} = - \frac{\mu}{\mu^{2}+y+\pi^{2}T^{2}/3} = - \frac{\mu}{D}.
\label{eq:dmu_dy}
\end{equation}
This relation is essential because the chemical potential is not independent of the mean field 
when the number density is held fixed.
\subsection{Derivation of the mean-field equation}
The stationary mean-field solutions satisfy
\begin{equation}
\frac{df}{d\bar{\omega}} = 0.
\end{equation}
Since $f=-F$ and $y=g_{\omega}^{2}\bar{\omega}^{2}$, we have
\begin{equation}
\frac{df}{d\bar{\omega}} = - \frac{dF}{dy}\frac{dy}{d\bar{\omega}} = - 2g_{\omega}^{2}
\bar{\omega}\frac{dF}{dy}.
\label{eq:first_derivative}
\end{equation}
We first calculate the total derivative of $F$ with respect to $y$. From Eq.~(\ref{eq:F_definition}),
\begin{align}
\frac{dF}{dy} ={}& \left(\frac{\mu^{3}}{3\pi^{2}} + \frac{\mu y}{\pi^{2}} + \frac{\mu T^{2}}{3}
\right)\frac{d\mu}{dy}\nonumber\\
&+ \frac{\mu^{2}}{2\pi^{2}} + \frac{y}{6\pi^{2}} + \frac{T^{2}}{6}
+ \frac{m_{\omega}^{2}}{2g_{\omega}^{2}} - \frac{\zeta y}{12}.
\end{align}
Using the number-density constraint,
\begin{equation}
\frac{\mu^{3}}{3\pi^{2}} + \frac{\mu y}{\pi^{2}} + \frac{\mu T^{2}}{3}=n,
\end{equation}
we obtain
\begin{equation}
\frac{dF}{dy} = n\frac{d\mu}{dy} + \frac{\mu^{2}}{2\pi^{2}} + \frac{y}{6\pi^{2}}
+ \frac{T^{2}}{6} + \frac{m_{\omega}^{2}}{2g_{\omega}^{2}} - \frac{\zeta y}{12}.
\end{equation}
Substituting Eq.~(\ref{eq:dmu_dy}), we finally get
\begin{equation}
\frac{dF}{dy} = \frac{\mu^{2}}{2\pi^{2}} + \frac{y}{6\pi^{2}} + \frac{T^{2}}{6}
- \frac{n\mu}{D} + \frac{m_{\omega}^{2}}{2g_{\omega}^{2}} - \frac{\zeta y}{12}.
\label{eq:dF_dy}
\end{equation}
Consequently, the mean-field equation becomes
\begin{equation}
-2g_{\omega}^{2}\bar{\omega} \frac{dF}{dy}=0.
\end{equation}
There are two possible classes of stationary solutions. The first solution is $\bar{\omega}=0$.

For $\bar{\omega}\neq0$, the stationary condition requires $dF/dy=0$. Therefore,
\begin{equation}
\frac{\mu^{2}}{2\pi^{2}} + \frac{y}{6\pi^{2}} + \frac{T^{2}}{6} - \frac{n\mu}{\mu^{2} + y
+ \pi^{2}T^{2}/3} + \frac{m_{\omega}^{2}}{2g_{\omega}^{2}} - \frac{\zeta y}{12}=0.
\label{eq:nonzero_gap}
\end{equation}
The nonzero mean-field solutions are thus determined by the simultaneous equations
\begin{align}
\mu^{3} + (3y + \pi^{2}T^{2})\mu &= 3\pi^{2}n, \nonumber\\
\frac{\mu^{2}}{2\pi^{2}} + \frac{y}{6\pi^{2}} + \frac{T^{2}}{6}
- \frac{n\mu}{\mu^{2} + y + \pi^{2}T^{2}/3} + \frac{m_{\omega}^{2}}{2g_{\omega}^{2}}
- \frac{\zeta y}{12} &=0.
\label{eq:system2}
\end{align}

\subsection{Stability analysis of the nonzero mean-field solution}
A stationary solution corresponds to a local minimum of the free-energy density if
\begin{equation}
\frac{d^{2}f}{d\bar{\omega}^{2}}>0.
\end{equation}
Starting from Eq.~(\ref{eq:first_derivative}), we obtain
\begin{equation}
\frac{d^{2}f}{d\bar{\omega}^{2}} = - 2g_{\omega}^{2}\frac{dF}{dy} - 4g_{\omega}^{4}
\bar{\omega}^{2}\frac{d^{2}F}{dy^{2}}.
\end{equation}
At a nonzero stationary solution, $dF/dy=0$. Hence,
\begin{equation}
\left.\frac{d^{2}f}{d\bar{\omega}^{2}}\right|_{\mathrm{stationary}}
= - 4g_{\omega}^{4}\bar{\omega}^{2}\frac{d^{2}F}{dy^{2}}.
\label{eq:second_derivative}
\end{equation}
Since $g_{\omega}^{4}\bar{\omega}^{2}>0$, stability requires $\frac{d^{2}F}{dy^{2}}<0$.
We now calculate the second derivative of $F$. Differentiating Eq.~(\ref{eq:dF_dy}), we 
find
\begin{align}
\frac{d^{2}F}{dy^{2}} ={}& \frac{\mu}{\pi^{2}}\frac{d\mu}{dy} + \frac{1}{6\pi^{2}}
- \frac{n}{D}\frac{d\mu}{dy} + \frac{n\mu}{D^{2}}\frac{dD}{dy} - \frac{\zeta}{12}.
\end{align}
Using
\begin{equation}
\frac{d\mu}{dy} = -\frac{\mu}{D},
\end{equation}
and
\begin{equation}
\frac{dD}{dy} = 2\mu\frac{d\mu}{dy} + 1 = 1 - \frac{2\mu^{2}}{D},
\end{equation}
we obtain
\begin{align}
\frac{d^{2}F}{dy^{2}} ={}& - \frac{\mu^{2}}{\pi^{2}D} + \frac{1}{6\pi^{2}} + \frac{n\mu}{D^{2}}
+ \frac{n\mu}{D^{2}}\left(1-\frac{2\mu^{2}}{D}\right) - \frac{\zeta}{12}.
\end{align}
Combining the terms gives
\begin{equation}
\frac{d^{2}F}{dy^{2}} = \frac{1}{6\pi^{2}} - \frac{\mu^{2}}{\pi^{2}D} + \frac{2n\mu(y+c)}{D^{3}}
- \frac{\zeta}{12}.
\label{eq:F_second_derivative}
\end{equation}
Therefore, the stability condition for a nonzero mean-field solution becomes
\begin{equation}
\frac{1}{6\pi^{2}} - \frac{\mu^{2}}{\pi^{2}D} + \frac{2n\mu(y+c)}{D^{3}} - \frac{\zeta}{12}<0,
\label{eq:nonzero_stability}
\end{equation}
where
\begin{equation}
D=\mu^{2}+y+\frac{\pi^{2}T^{2}}{3}, \qquad c=\frac{\pi^{2}T^{2}}{3}.
\end{equation}
Equations~(\ref{eq:system2}), and (\ref{eq:nonzero_stability}) together determine the stable nonzero 
mean-field solutions.

We now examine the stability of the solution $\bar{\omega}=0$. At $y=0$, the number-density equation 
becomes
\begin{equation}
\mu_{0}^{3}+\pi^{2}T^{2}\mu_{0} = 3\pi^{2}n.
\label{eq:mu_zero}
\end{equation}
The second derivative of the free-energy density is
\begin{equation}
\frac{d^{2}f}{d\bar{\omega}^{2}} = - 2g_{\omega}^{2}\frac{dF}{dy} - 4g_{\omega}^{4}\bar{\omega}^{2}
\frac{d^{2}F}{dy^{2}}.
\end{equation}
At $\bar{\omega}=0$, the second term vanishes. Thus, we find
\begin{equation}
\left.\frac{d^{2}f}{d\bar{\omega}^{2}}\right|_{\bar{\omega}=0} = - 2g_{\omega}^{2}
\left.\frac{dF}{dy}\right|_{y=0}.
\end{equation}
Using Eq.~(\ref{eq:dF_dy}), we obtain
\begin{equation}
\left.\frac{d^{2}f}{d\bar{\omega}^{2}}\right|_{\bar{\omega}=0} =
- 2g_{\omega}^{2}\left[\frac{\mu_{0}^{2}}{2\pi^{2}} + \frac{T^{2}}{6}
- \frac{n\mu_{0}}{\mu_{0}^{2}+\pi^{2}T^{2}/3} + \frac{m_{\omega}^{2}}{2g_{\omega}^{2}}\right].
\label{eq:zero_second_derivative}
\end{equation}
Therefore, the zero mean-field solution is stable if
\begin{equation}
\frac{\mu_{0}^{2}}{2\pi^{2}} + \frac{T^{2}}{6} - \frac{n\mu_{0}}{\mu_{0}^{2}+\pi^{2}T^{2}/3}
+ \frac{m_{\omega}^{2}}{2g_{\omega}^{2}} < 0.
\label{eq:zero_stability}
\end{equation}
Here, $\mu_{0}$ is determined by Eq.~(\ref{eq:mu_zero}).

The critical temperature $T_c$ is determined by the following condition:
\begin{equation}
\frac{\mu_0^2}{2\pi^2} + \frac{T_c^2}{6} - \frac{n\mu_0}{\mu_0^2+\pi^2T_c^2/3}
+ \frac{m_\omega^2}{2g_\omega^2}=0.
\end{equation}
The chemical potential $\mu_0$ is related to the number density $n$ through
\begin{equation}
\mu_0^3+\pi^2T_c^2\mu_0=3\pi^2n.
\end{equation}
We first express the number density in terms of the chemical potential and critical temperature using
the above equation:
\begin{equation}
n = \frac{\mu_0}{3\pi^2}\left(\mu_0^2+\pi^2T_c^2\right).
\end{equation}
A direct substitution leads to the following relation
\begin{align}
&\frac{\mu_0^2}{2\pi^2} + \frac{T_c^2}{6} - \frac{\mu_0^2}{3\pi^2}
\frac{\mu_0^2 + \pi^2T_c^2}{\mu_0^2 + \pi^2T_c^2/3} + \frac{m_\omega^2}{2g_\omega^2} = 0.
\label{eq2}
\end{align}
To simplify this equation, we introduce the dimensionless variables
\begin{equation}
r = \frac{\pi^2T_c^2}{\mu_0^2}, \qquad \alpha = \frac{\pi^2 m_\omega^2}{g_\omega^2\mu_0^2}.
\end{equation}
Using these definitions, the previous relation becomes
\begin{equation}
\frac{1}{2} + \frac{r}{6} - \frac{1 + r}{3(1 + r/3)} + \frac{\alpha}{2}=0.
\end{equation}
which is equivalent to
\begin{equation}
(1 + \alpha)(3 + r) + \frac{r(3 + r)}{3} - 2(1 + r)=0.
\end{equation}
The above equation can also be expressed as
\begin{equation}
r^2 + 3\alpha r + 3 + 9\alpha=0.
\label{eq1}
\end{equation}
Solving this quadratic equation, we obtain
\begin{equation}
r = \frac{-3\alpha\pm\sqrt{9\alpha^2 - 36\alpha - 12}}{2}.
\label{eq}
\end{equation}
Since $r=\frac{\pi^2T_c^2}{\mu_0^2}\geq 0$, a physically acceptable solution requires a non-negative 
real root. However, for positive $m_\omega^2, g_\omega^2$, and $\mu_0^2$, we have $\alpha = \frac{\pi^2 
m_\omega^2}{g_\omega^2 \mu_0^2}>0$. Consequently, every term in Eq.~\eqref{eq1} is positive for $r\geq0$:
$r^2 + 3\alpha r + 3 + 9\alpha > 0$. Therefore, the criticality condition cannot be satisfied for any 
non-negative value of $r$. Hence, for the given free-energy density and number-density relation, we 
conclude that there is not finite critical temperature and the symmetry breaking occurs even at zero
temperature.

\subsection{Critical temperature and order of the phase transition for $m_\omega^2<0$}
We now investigate the phase transition associated with the vector order parameter $\bar{\omega}$ for 
a negative vector mass squared, $m_\omega^2<0$. Introducing the positive mass scale
\begin{equation}
M = \sqrt{-m_\omega^2}, \qquad m_\omega^2 = - M^2,
\end{equation}
we define the dimensionless variables
\begin{equation}
x = \frac{\bar\omega}{M}, \qquad \bar T=\frac{T}{M}, \qquad \bar\mu=\frac{\mu_L+\mu_R}{2M},
\end{equation}
where $\bar\mu$ and $\bar T$ are treated as independent thermodynamic variables. The dimensionless 
chemical potentials of the two chiral components are
\begin{equation}
\bar\mu_L = \bar\mu + g_\omega x, \qquad \bar\mu_R = \bar\mu - g_\omega x.
\label{eq:muLR_independent}
\end{equation}
The dimensionless pressure is given by
\begin{equation}
\begin{split}
\frac{P}{M^4} = \frac{\bar\mu^4}{12\pi^2} + \frac{\bar\mu^2\bar T^2}{6} + \frac{7\pi^2\bar T^4}{180}
+ \left[\frac{g_\omega^2\bar\mu^2}{2\pi^2} + \frac{g_\omega^2\bar T^2}{6} - \frac12\right]x^2
+ \left[\frac{g_\omega^4}{12\pi^2} - \frac{\zeta g_\omega^4}{24}\right]x^4.
\end{split}
\label{eq:pressure_mu_T_exact}
\end{equation}
The corresponding dimensionless grand-potential density is
\begin{equation}
\mathcal F(\bar\mu,\bar T,x) = -\frac{P}{M^4}.
\label{eq:grand_potential}
\end{equation}
Since $\bar\mu$ and $\bar T$ are independent variables, the equilibrium value of the order parameter 
is obtained by minimizing $\mathcal F$ at fixed $(\bar\mu,\bar T)$.

\paragraph{Critical temperature.}
The symmetric phase corresponds to $x=0$. Its stability is determined by the curvature of the grand 
potential,
\begin{equation}
\left.\frac{\partial^2\mathcal F}{\partial x^2}\right|_{x=0} =  1 - \frac{g_\omega^2\bar\mu^2}{\pi^2}
- \frac{g_\omega^2\bar T^2}{3}.
\label{eq:curvature_mu_T}
\end{equation}
A continuous phase transition occurs when this curvature vanishes. Therefore, the criticality condition 
is
\begin{equation}
\frac{g_\omega^2\bar\mu^2}{\pi^2} + \frac{g_\omega^2\bar T_c^2}{3} = 1.
\label{eq:criticality_mu_T}
\end{equation}
Solving for the critical temperature, we obtain
\begin{equation}
\bar T_c(\bar\mu) = \sqrt{\frac{3}{g_\omega^2} - \frac{3\bar\mu^2}{\pi^2}}.
\label{eq:Tc_mu}
\end{equation}
In physical units, this becomes
\begin{equation}
T_c(\mu) = M\sqrt{\frac{3}{g_\omega^2} - \frac{3\mu^2}{\pi^2M^2}}.
\label{eq:Tc_physical_mu}
\end{equation}
The critical temperature is real and nonnegative provided
\begin{equation}
0\leq\bar\mu\leq\frac{\pi}{g_\omega}, \qquad g_\omega>0.
\end{equation}
Thus, Eq.~(\ref{eq:Tc_mu}) determines the critical-temperature curve directly in the $(\bar\mu, 
\bar T)$ plane.

\paragraph{Nature of the phase transition.}
The order of the phase transition can be established directly from the exact grand potential, without 
performing a Landau expansion. Subtracting its value at the symmetric configuration, we obtain
\begin{equation}
\begin{split}
\Delta\mathcal F &= \mathcal F(\bar\mu,\bar T,x) - \mathcal F(\bar\mu,\bar T,0)
= a(\bar\mu,\bar T)x^2 + b x^4,
\end{split}
\label{eq:exact_free_energy_difference}
\end{equation}
where
\begin{equation}
a(\bar\mu,\bar T) = \frac12-\frac{g_\omega^2\bar\mu^2}{2\pi^2} - \frac{g_\omega^2\bar T^2}{6}, \ 
b = \frac{g_\omega^4}{24} \left(\zeta-\frac{2}{\pi^2}\right).
\label{eq:ab_exact}
\end{equation}
For a stable symmetry-broken phase, the quartic coefficient must be positive: $\zeta>\frac{2}{\pi^2}$.
The exact stationarity condition, $\partial\mathcal F/\partial x=0$, becomes
\begin{equation}
x\left[2a(\bar\mu,\bar T) + 4bx^2\right]=0.
\end{equation}
Besides the symmetric solution $x=0$, the nonzero equilibrium solutions are
\begin{equation}
x_{\rm eq}^2 = \frac{6\left(\displaystyle\frac{g_\omega^2\bar\mu^2}{\pi^2}
+\frac{g_\omega^2\bar T^2}{3} - 1\right)}{g_\omega^4\left(\zeta-\dfrac{2}{\pi^2}\right)}.
\label{eq:exact_order_parameter}
\end{equation}
These solutions exist when
\begin{equation}
\frac{g_\omega^2\bar\mu^2}{\pi^2} + \frac{g_\omega^2\bar T^2}{3}>1,
\end{equation}
which corresponds to the symmetry-broken phase. For $\bar T > \bar T_c(\bar\mu)$, the equilibrium 
order parameter is therefore nonzero, whereas for $\bar T\leq\bar T_c(\bar\mu)$, the symmetric 
configuration is the equilibrium solution. In particular,
\begin{equation}
x_{\rm eq} =
\begin{cases}
\displaystyle\sqrt{\frac{2g_\omega^2}{\zeta-\dfrac{2}{\pi^2}}
\left(\bar T^2-\bar T_c^2\right)},
& \bar T \geq \bar T_c,\\[3mm]
0,&\bar T < \bar T_c.
\end{cases}
\label{eq:order_parameter_temperature}
\end{equation}
Furthermore, for $\zeta>2/\pi^2$, the curvature at the nonzero stationary solution is
\begin{equation}
\left.\frac{\partial^2\mathcal F}{\partial x^2}\right|_{x=x_{\rm eq}} = - 4a(\bar\mu,\bar T)>0,
\end{equation}
confirming that it is a local minimum. Since the exact grand-potential difference is a positive quartic 
polynomial in $x$, this minimum is also the global minimum. At the critical temperature,
\begin{equation}
\lim_{\bar T\rightarrow\bar T_c^-}x_{\rm eq}=0.
\end{equation}
Consequently, the order parameter vanishes continuously at the transition, and there is no discontinuous 
jump or coexistence of two distinct minima. The transition is therefore second order. Close to the critical temperature, Eq.~(\ref{eq:order_parameter_temperature}) gives
\begin{equation}
x_{\rm eq}\propto (\bar T - \bar T_c)^{1/2}.
\end{equation}
Hence, the mean-field critical exponent of the order parameter is $\beta_{\rm crit}=1/2$.

Since the dimensionless chemical potential and temperature are the independent variables, the total 
dimensionless number density is determined from
\begin{equation}
bn = 3\pi^{2}\frac{\partial(P/M^4)}{\partial\bar\mu} = \bar\mu^3 +  \left(\pi^2\bar T^2 + 3g_\omega^2x^2\right)
\bar\mu.
\label{eq:density_mu_T}
\end{equation}
In particular, along the critical-temperature curve, the density of the symmetric phase is
\begin{equation}
bn_c(\bar\mu) = \bar\mu^3+\pi^2\bar T_c^2(\bar\mu)\bar\mu.
\label{eq:critical_density_mu}
\end{equation}
Using Eq.~(\ref{eq:Tc_mu}), this can also be expressed as
\begin{equation}
bn_c(\bar\mu) = \bar\mu^3 + \frac{3\pi^2\bar\mu}{g_\omega^2}\left(1 - \frac{g_\omega^2\bar\mu^2}{\pi^2}
\right).
\end{equation}
Therefore, the phase boundary can be represented directly in the $(\bar\mu,\bar T)$ plane, with the 
corresponding number density obtained from Eq.~(\ref{eq:density_mu_T}).

The occurrence of symmetry breaking at high temperature can be understood from the interplay between the 
bare restoring contribution and the thermal response of the fermionic degrees of freedom. In the present 
theory, a nonzero vector order parameter generates a splitting between the effective chemical potentials 
of the two chiral sectors, $(\bar\mu_L-\bar\mu_R=2g_\omega x)$. Consequently, the fermionic pressure 
increases with the square of this splitting. In particular, its temperature-dependent contribution contains 
the positive term $(g_\omega^2\bar T^2x^2/6)$. Since the grand potential is the negative of the pressure, 
this produces a negative quadratic contribution, $(-g_\omega^2\bar T^2x^2/6)$, which favours a nonzero 
order parameter. At sufficiently low temperatures, the positive bare restoring contribution dominates, 
and the symmetric configuration remains energetically favourable. However, as the temperature increases, 
the thermal fermionic contribution becomes progressively stronger and eventually overcomes the restoring contribution at $(\bar T=\bar T_c(\bar\mu))$. Beyond this critical temperature, the symmetric configuration 
becomes unstable and the system develops a nonzero order parameter. This phenomenon is known as inverse 
symmetry breaking or symmetry non-restoration \cite{PhysRevD.9.3357, PhysRevD.20.3390, pietroni1997inverse, 
pinto2000nonperturbative}, in contrast to the conventional thermal restoration of spontaneously broken 
symmetries. The positive quartic coefficient ensures that the resulting symmetry-broken phase is stable.

\section{Thermodynamic observables}
\begin{figure}
\begin{center}
\includegraphics[height = 7cm, width = 12cm]{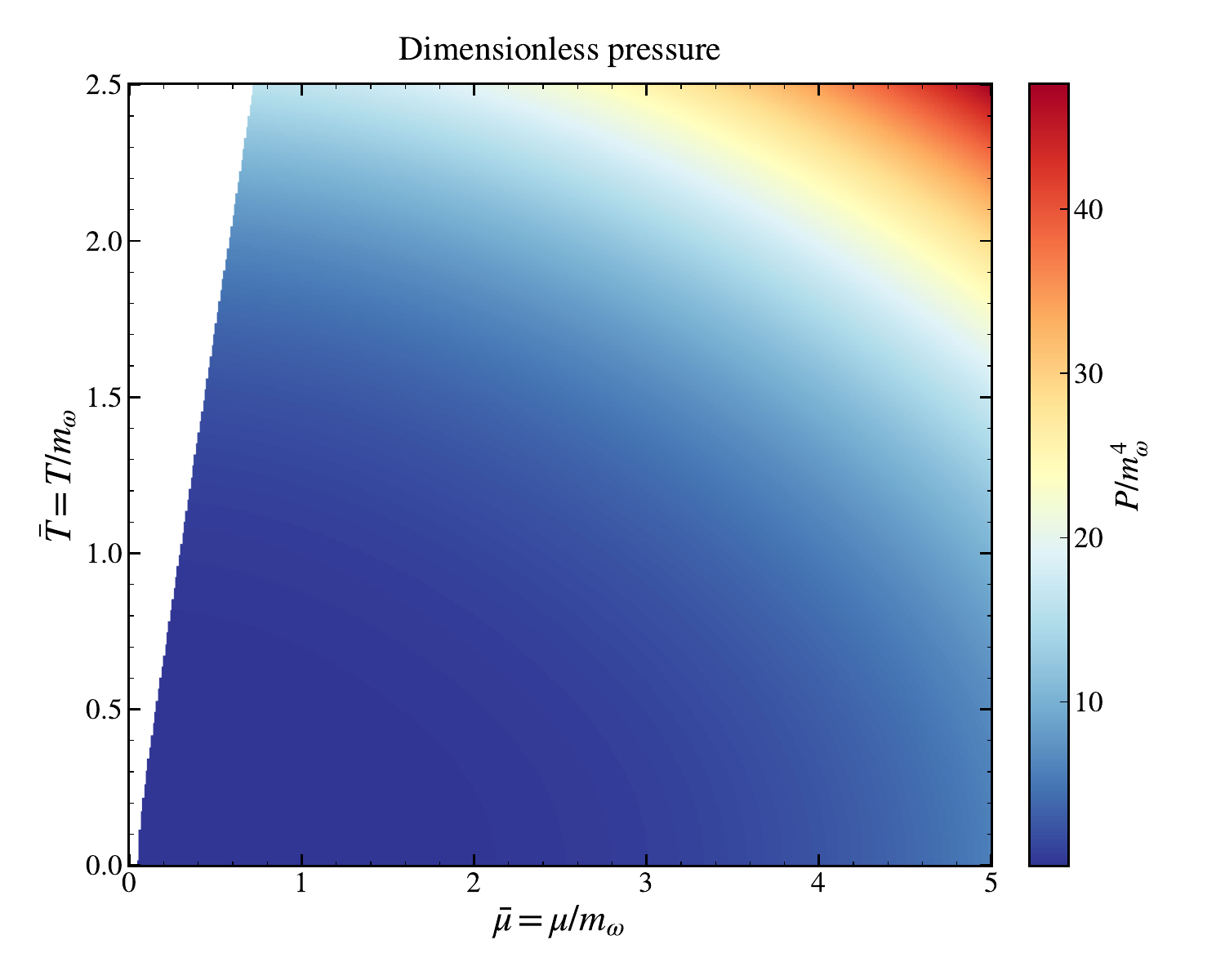}
\includegraphics[height = 7cm, width = 12cm]{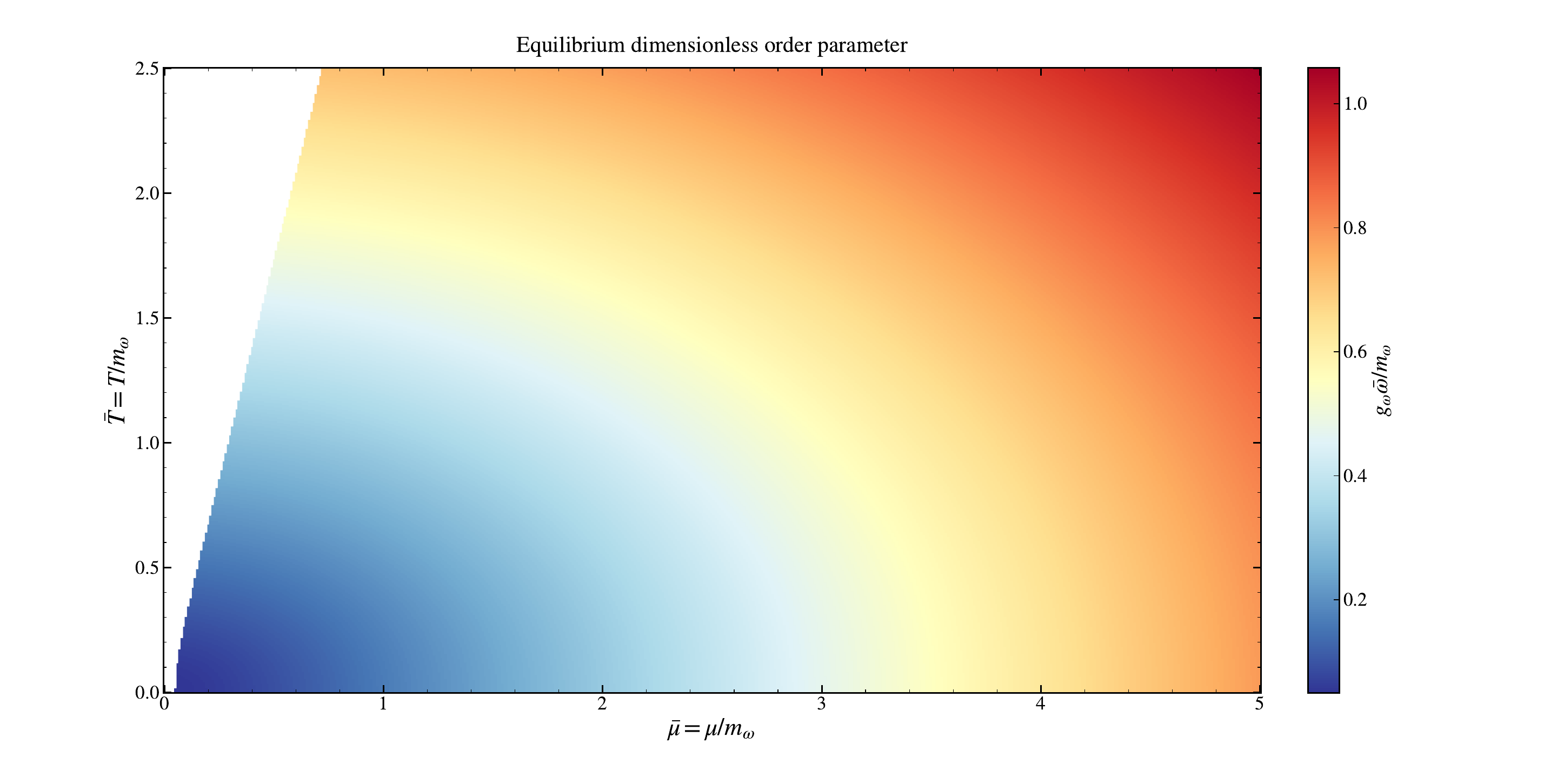}
\end{center}
\caption{Plot of the dimensionless pressure $P/m_{\omega}^{4}$ and $\frac{\bar{\omega}}{m_{\omega}}$ as functions of $\bar{\mu}$ and $\bar{T}$.}
\label{FIG.1}
\end{figure}

\begin{figure}
\begin{center}
\includegraphics[height = 7cm, width = 12cm]{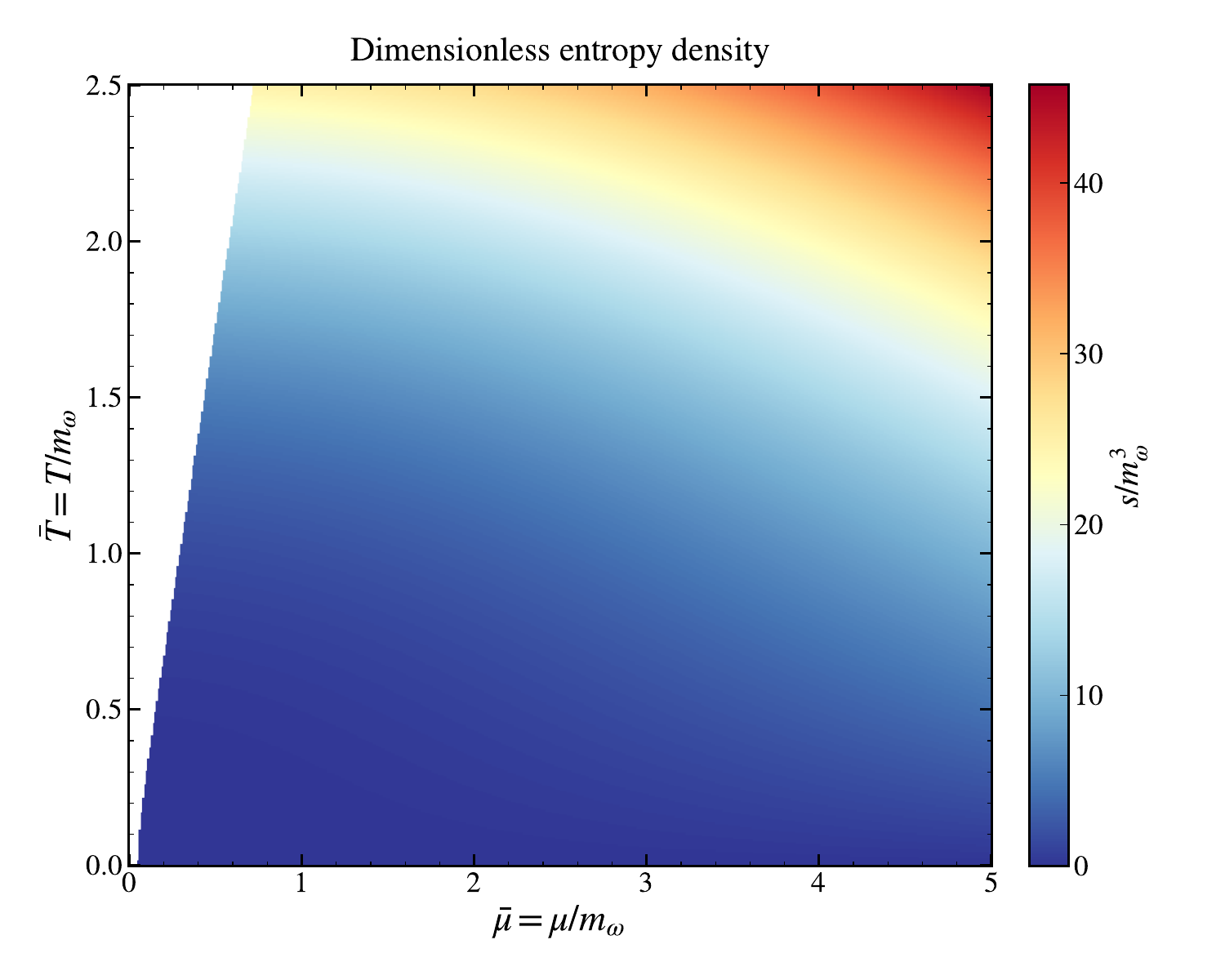}
\includegraphics[height = 7cm, width = 12cm]{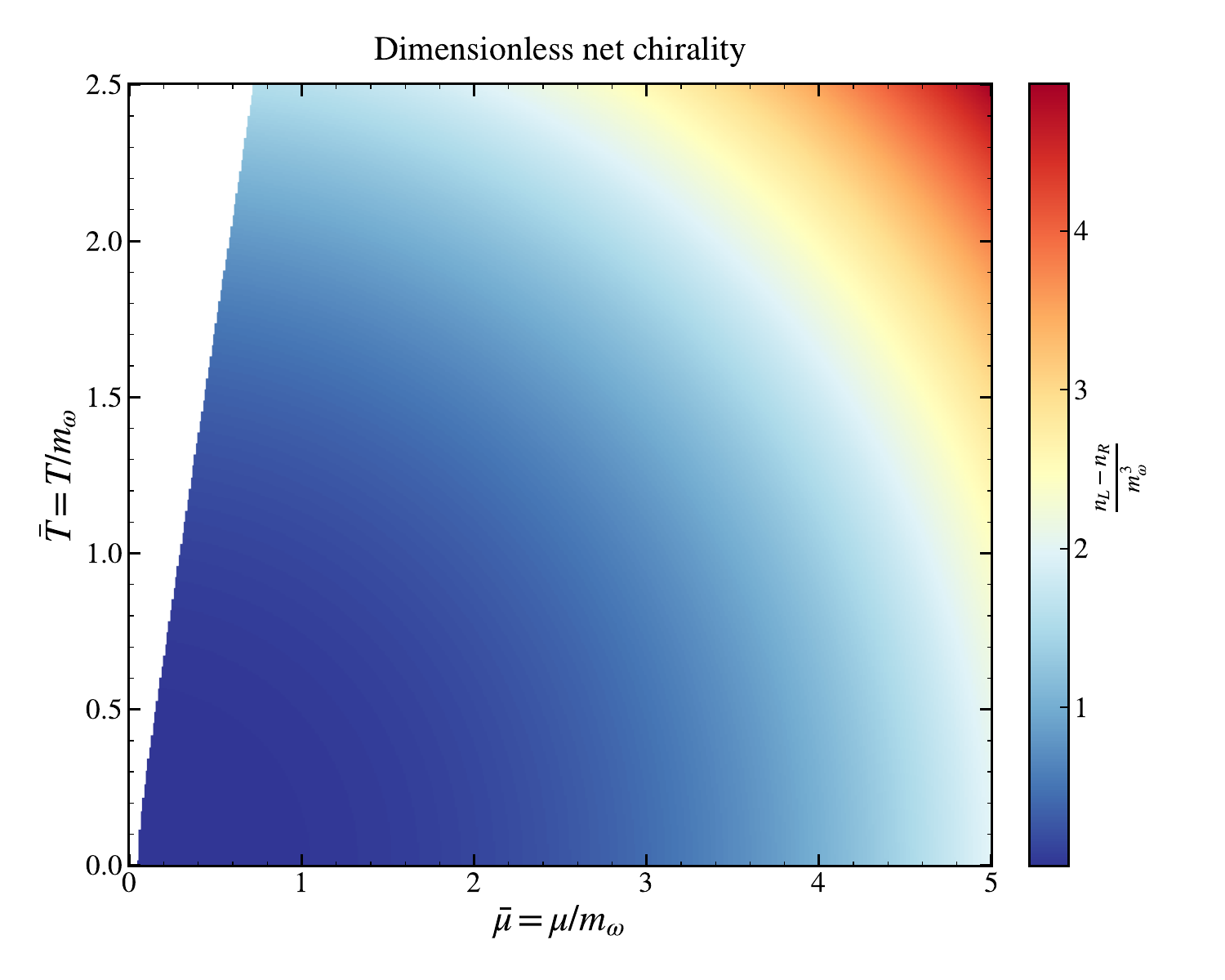}
\end{center}
\caption{Plot of the dimensionless entropy density $s/m_{\omega}^{3}$ and $\frac{n_{L} - n_{R}}{m_{\omega}^{3}}$ as functions of $\bar{\mu}$ and $\bar{T}$.}
\label{FIG.2}
\end{figure}

The expression of number density can be expressed as
\begin{equation}\label{Eq. 23}
\begin{split}
n & = - \frac{\partial f}{\partial\mu} = - \left(\frac{\partial f}{\partial \mu_{R}} + 
\frac{\partial f}{\partial\mu_{L}}\right)\\
 & = \frac{\mu_{R}^{3}}{6\pi^{2}} + \frac{\mu_{L}^{3}}{6\pi^{2}} + \frac{\mu_{R}T^{2}}{6}
 + \frac{\mu_{L}T^{2}}{6}\\
 & = \frac{\mu^{3}}{3\pi^{2}} + \frac{\mu}{\pi^{2}}(g_{\omega}\bar{\omega})^{2} + \frac{\mu 
 T^{2}}{3}. 
\end{split}
\end{equation}
The above equation can also be expressed as $n = n_{R} + n_{L}$ where
\begin{equation}\label{Eq. 24}
n_{R} = \frac{\mu_{R}^{3}}{6\pi^{2}} + \frac{\mu_{R}T^{2}}{6}, \ n_{L} = \frac{\mu_{L}^{3}
}{6\pi^{2}} + \frac{\mu_{L}T^{2}}{6}.
\end{equation}
On the other hand, we also have the following relations
\begin{equation}\label{Eq. 25}
\begin{split}
n_{L} - n_{R} & = (\mu_{L} - \mu_{R})\Big[\frac{T^{2}}{6} + \frac{\mu_{R}^{2} + \mu_{L}^{2}
 + \mu_{R}\mu_{L}}{6\pi^{2}}\Big]\\
\mu_{L} - \mu_{R} & = 2g_{\omega}\bar{\omega}.
\end{split}
\end{equation}
Solutions of the equations in (\ref{Eq. 24}) are given by
\begin{equation}\label{Eq. 26}
\begin{split}
\mu_{R} & = \left(3\pi^{2}n_{R} + \sqrt{(3\pi^{2}n_{R})^{2} + \left(\frac{\pi^{2}T^{2}}{3}
\right)^{3}}\right)^{1/3}
 + \left(3\pi^{2}n_{R} - \sqrt{(3\pi^{2}n_{R})^{2} + \left(\frac{\pi^{2}T^{2}}{3}
\right)^{3}}\right)^{1/3}\\
\mu_{L} & = \left(3\pi^{2}n_{L} + \sqrt{(3\pi^{2}n_{L})^{2} + \left(\frac{\pi^{2}T^{2}}{3}
\right)^{3}}\right)^{1/3}
 + \left(3\pi^{2}n_{L} - \sqrt{(3\pi^{2}n_{L})^{2} + \left(\frac{\pi^{2}T^{2}}{3}
\right)^{3}}\right)^{1/3}. 
\end{split}
\end{equation}
Having the above relations, we can obtain the functions $n_{R}(n, T, g_{\omega}\bar{\omega})$ 
and $n_{L}(n, T, g_{\omega}\bar{\omega})$ by solving the following two equations
\begin{equation}\label{Eq. 27}
n_{R} + n_{L} = n, \ \mu_{L}(n_{L}, T) - \mu_{R}(n_{R}, T) = 2g_{\omega}\bar{\omega}.
\end{equation}
Defining $b = 3\pi^{2}/m_{\omega}^{3}$ and $\bar{T} = T/m_{\omega}$, the above two relations
can be expressed as 
\begin{equation}\label{Eq. 28}
bn_{R} + bn_{L} = bn, \ \frac{\mu_{L}(n_{L}, T)}{m_{\omega}} - \frac{\mu_{R}(n_{R}, T)}{m_{\omega}} 
= 2(g_{\omega}/m_{\omega})\bar{\omega},
\end{equation}
where
\begin{equation}\label{Eq. 29}
\begin{split}
\frac{\mu_{R}}{m_{\omega}} & = \left(bn_{R} + \sqrt{(bn_{R})^{2} + \left(\frac{\pi^{2}\bar{T}
^{2}}{3}\right)^{3}}\right)^{1/3}
 + \left(bn_{R} - \sqrt{(bn_{R})^{2} + \left(\frac{\pi^{2}\bar{T}^{2}}{3}\right)^{3}}\right)
^{1/3}\\
\frac{\mu_{L}}{m_{\omega}} & = \left(bn_{L} + \sqrt{(bn_{L})^{2} + \left(\frac{\pi^{2}\bar{T}
^{2}}{3}\right)^{3}}\right)^{1/3}
 + \left(bn_{L} - \sqrt{(bn_{L})^{2} + \left(\frac{\pi^{2}\bar{T}^{2}}{3}\right)^{3}}\right)^{1/3}.
\end{split}
\end{equation}
Therefore, the expression of pressure $P$ as a function of $\bar{T}, bn, (g_{\omega}/m_{\omega})
\bar{\omega}$ can also be expressed in the following manner
\begin{equation}\label{Eq. 30}
\begin{split}
P & = \frac{m_{\omega}^{4}}{2}\Big[\frac{\mu_{R}^{4}}{12\pi^{2}m_{\omega}^{4}} 
 + \frac{\mu_{R}^{2}\bar{T}^{2}}{6m_{\omega}^{2}} + \frac{\mu_{L}^{4}}{12\pi^{2}
 m_{\omega}^{4}} + \frac{\mu_{L}^{2}\bar{T}^{2}}{6m_{\omega}^{2}}
 + \frac{7\pi^{2}\bar{T}^{4}}{90} + \frac{\bar{\omega}^{2}}{m_{\omega}^{2}}
 - \frac{\zeta g_{\omega}^{4}}{12m_{\omega}^{4}}\bar{\omega}^{4}\Big].
\end{split}
\end{equation}
The figures for the dimensionless pressure $P/m_{\omega}^{4}$ and $\frac{\bar{\omega}}{m_{\omega}}$ as functions of $\bar{\mu}$ and $\bar{T}$ are plotted in Fig. \ref{FIG.1}.
On the other hand, the total energy density is expressed as
\begin{equation}\label{Eq. 31}
\begin{split}
\rho & = \mu n + Ts - P,
\end{split}
\end{equation}
where the entropy density $s$ is given by
\begin{equation}\label{Eq. 32}
s = \frac{\partial P}{\partial T} = m_{\omega}^{3}\left(\frac{7\pi^{2}\bar{T}^{3}}{45} + 
 \frac{\mu_{R}^{2}\bar{T}}{6m_{\omega}^{2}} + \frac{\mu_{L}^{2}\bar{T}}{6m_{\omega}^{2}}
 \right).
\end{equation}
Therefore, the energy density can be expressed as
\begin{equation}\label{Eq. 33}
\begin{split}
\rho & = \frac{m_{\omega}^{4}}{3\pi^{2}}\left(\frac{\mu_{R}}{m_{\omega}} + \frac{\mu_{L}}
{m_{\omega}}\right)(bn_{R} + bn_{L})
 + m_{\omega}^{4}\left(\frac{7\pi^{2}\bar{T}^{4}}{45} + 
 \frac{\mu_{R}^{2}\bar{T}^{2}}{6m_{\omega}^{2}} + \frac{\mu_{L}^{2}\bar{T}^{2}}{6m_{\omega}^{2}}
 \right) - P.
\end{split}
\end{equation}
The net chirality of the system is given by
\begin{equation}\label{Eq. 34}
\begin{split}
n_{L} - n_{R} & = m_{\omega}^{3}\left(\frac{\mu_{L}}{m_{\omega}} - \frac{\mu_{R}}{m_{\omega}}\right)\Big[\frac{\bar{T}^{2}}{6} + \frac{\mu_{R}^{2} + \mu_{L}^{2} + \mu_{R}\mu_{L}}{6\pi^{2}m_{\omega}^{2}}\Big]\\
 & = m_{\omega}^{3}\left(\frac{g_{\omega}\bar{\omega}}{m_{\omega}}\right)\left(\frac{\bar{T}^{2}}{3} 
 + \frac{\mu_{R}^{2} + \mu_{L}^{2} + \mu_{R}\mu_{L}}{3\pi^{2}m_{\omega}^{2}}\right).
\end{split}
\end{equation} 
The dimensionless net chiral density and entropy density are plotted as functions of $\bar{\mu}$ and $\bar{T}$
in Fig. \ref{FIG.2}. 
In order to find the speed of sound from the equation of state, we consider constant entropy 
per particle defined by $s = s_{0}n$ which leads to $\bar{T}(n)$ such that
\begin{equation}\label{Eq. 35}
s_{0}bn = 3\pi^{2}\left(\frac{7\pi^{2}\bar{T}^{3}}{45} + \frac{\mu_{R}^{2}\bar{T}}{6m_{\omega}^{2}}
 + \frac{\mu_{L}^{2}\bar{T}}{6m_{\omega}^{2}}\right).
\end{equation}
Then, one may also in principle compute the speed of sound using the following definition
\begin{equation}
c_{s}^{2} = \frac{dP}{d\rho}|_{\bar{T} = \bar{T}(bn)}.
\end{equation}
\begin{figure}
\begin{center}
\includegraphics[height = 7cm, width = 12cm]{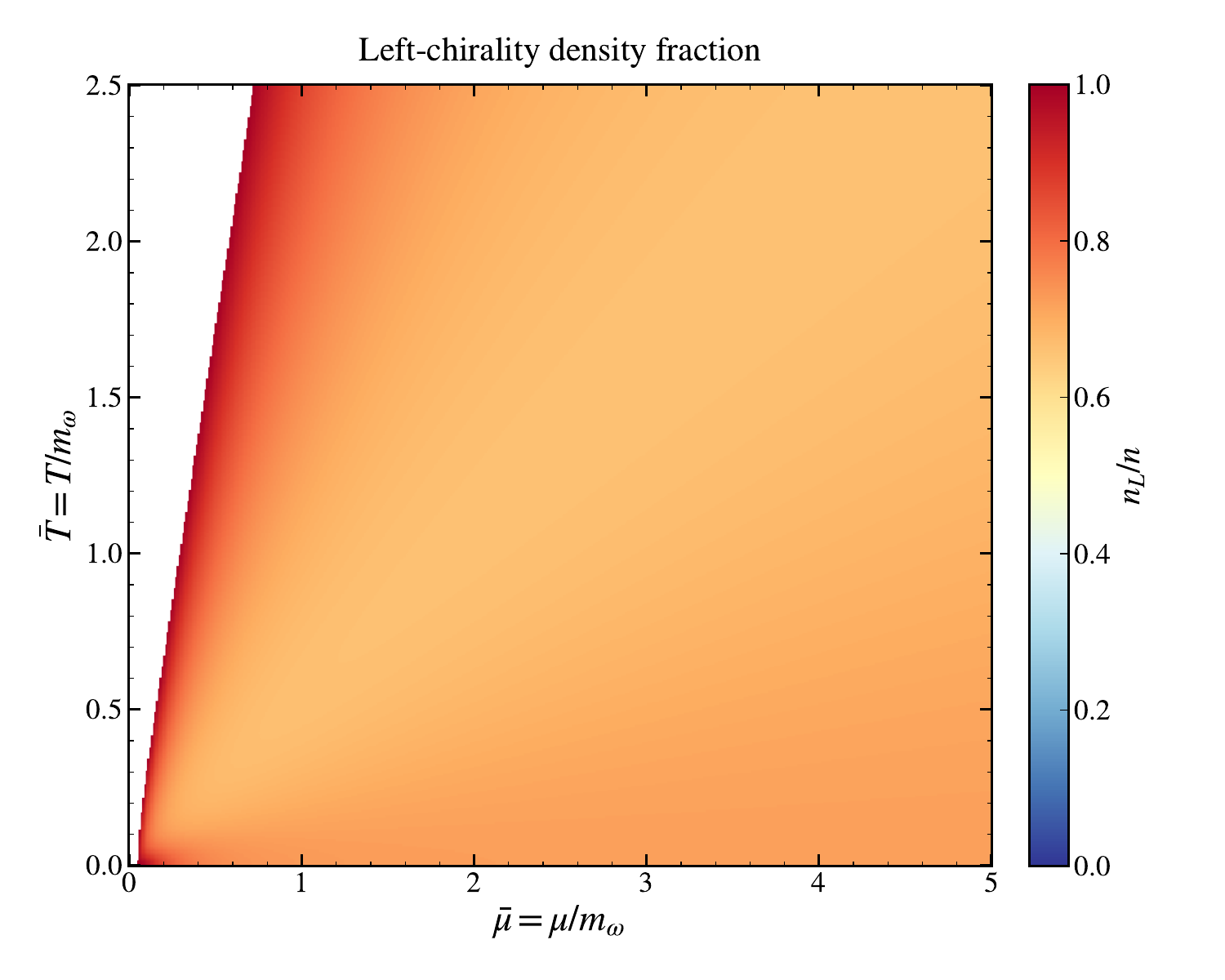}
\includegraphics[height = 7cm, width = 12cm]{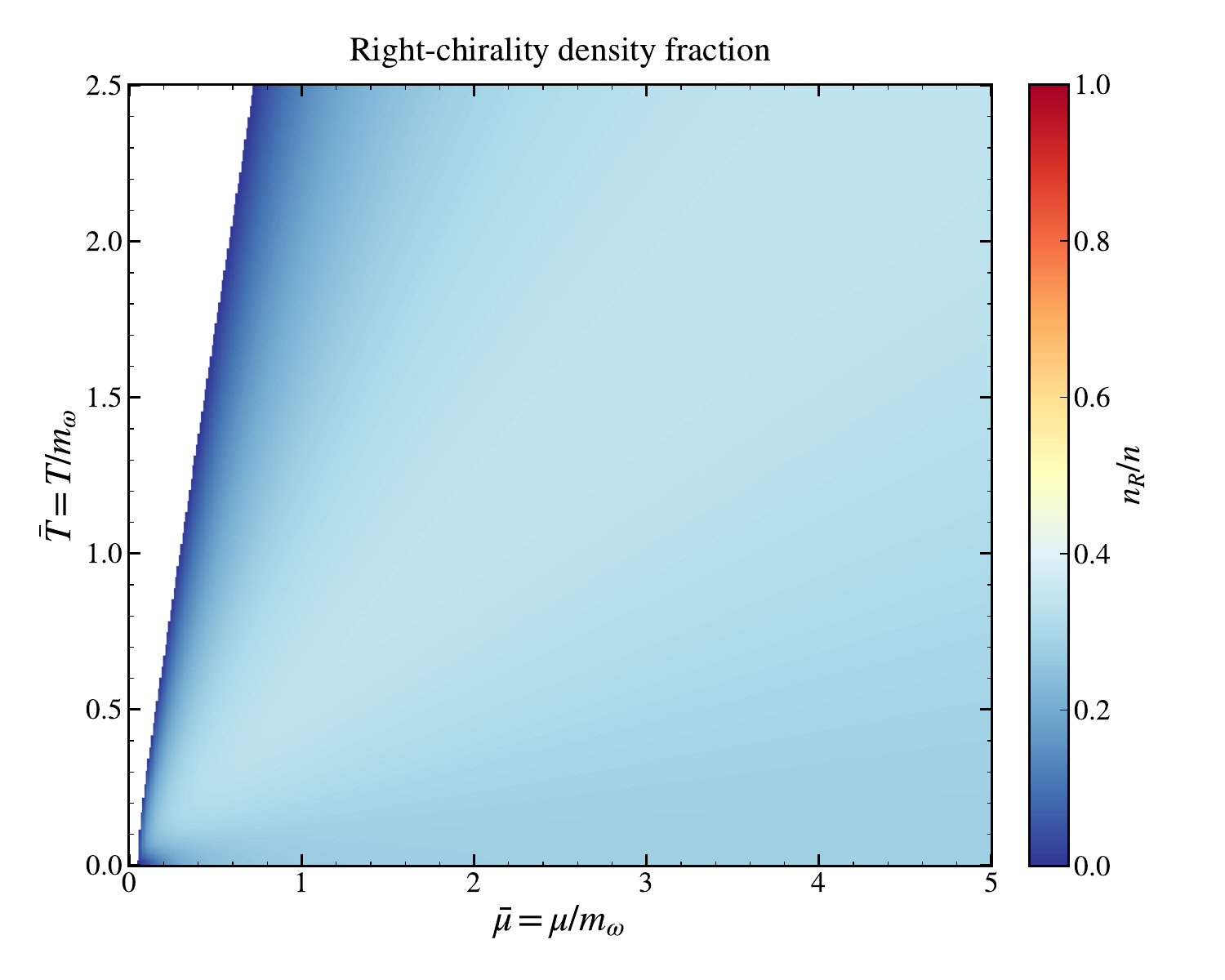}
\end{center}
\caption{Plot of $\frac{n_{L, R}}{n}$ as a functions of $\bar{\mu}$ and $\bar{T}$.}
\label{FIG.4}
\end{figure}
The specific heat capacity is computed as
\begin{equation}
C_{v} = \frac{\partial\rho}{\partial T} = m_{\omega}^{3}\left(\frac{7\pi^{2}}{15}\bar{T}^{3} 
+ \frac{\mu_{R}^{2}\bar{T}}{6m_{\omega}^{2}} + \frac{\mu_{L}^{2}\bar{T}}{6m_{\omega}^{2}}\right),
\end{equation}
which is plotted in Fig. \ref{FIG.5}. The same thermodynamic observables for negative mass
squared value are plotted in Fig. \ref{FIG.6}-\ref{FIG.8}.
\begin{figure}
\begin{center}
\includegraphics[height = 7cm, width = 9cm]{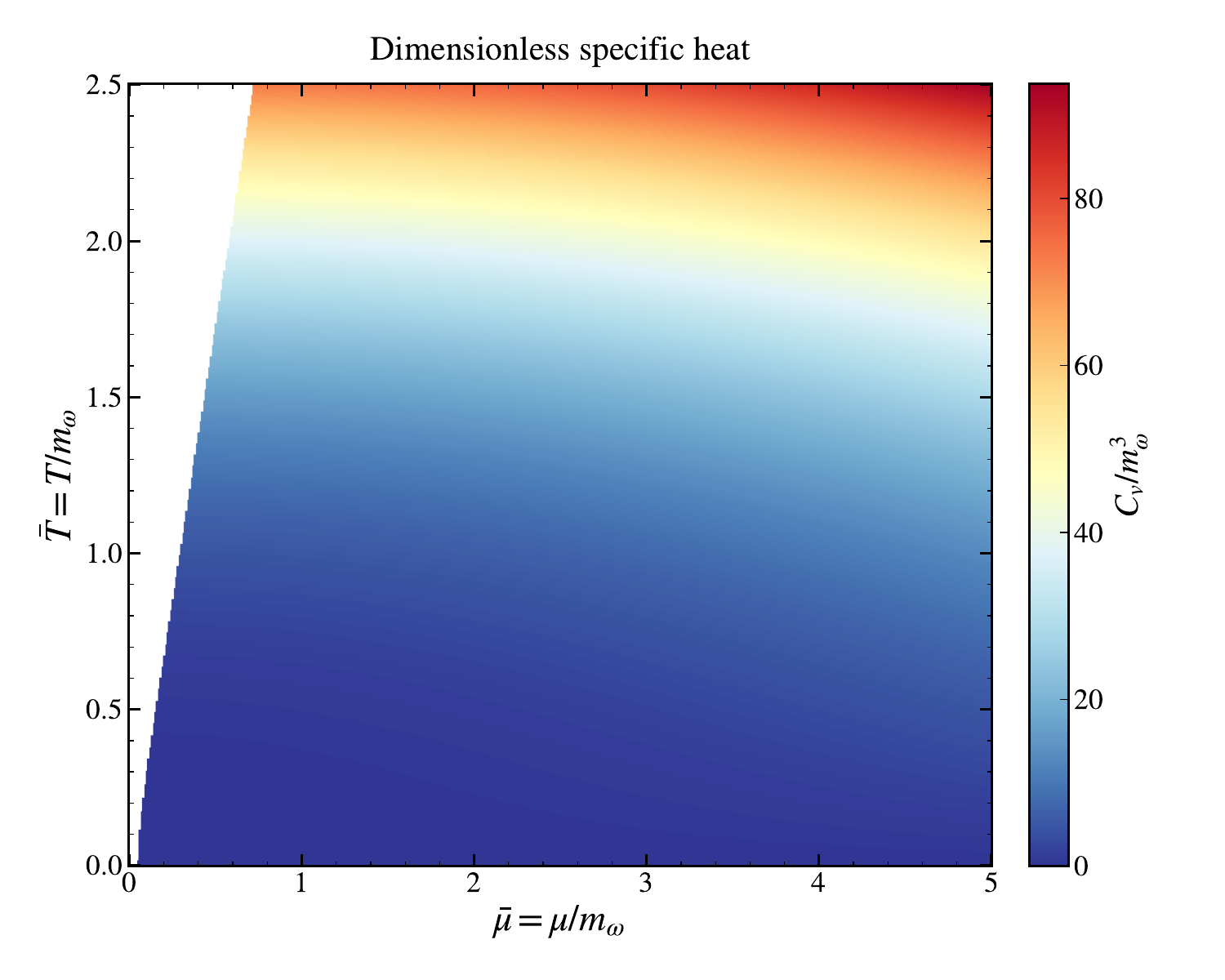}
\end{center}
\caption{Plot of $\frac{C_{v}}{m_{\omega}^{3}}$ as a function of $\bar{\mu}$ and $\bar{T}$.}
\label{FIG.5}
\end{figure}
\begin{figure}
\begin{center}
\includegraphics[height = 7cm, width = 9cm]{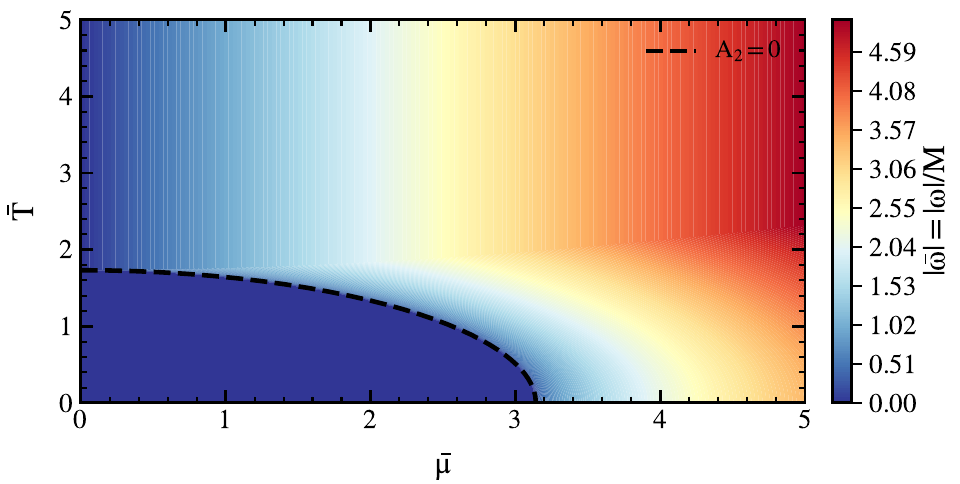}
\includegraphics[height = 7cm, width = 9cm]{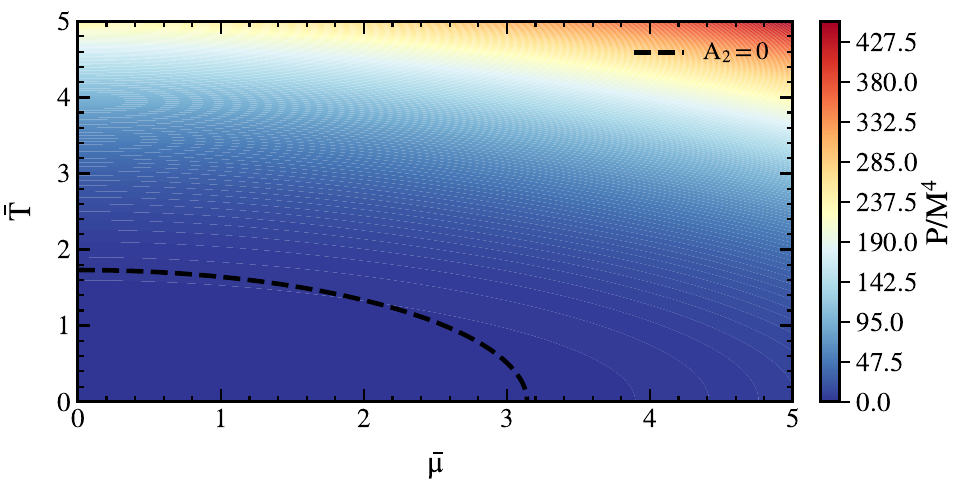}
\end{center}
\caption{Plot of the dimensionless pressure $P/M^{4}$ and $\frac{\bar{\omega}}{M}$ as functions 
of $\bar{\mu}$ and $\bar{T}$ for negative mass squared theory.}
\label{FIG.6}
\end{figure}
\begin{figure}
\begin{center}
\includegraphics[height = 7cm, width = 9cm]{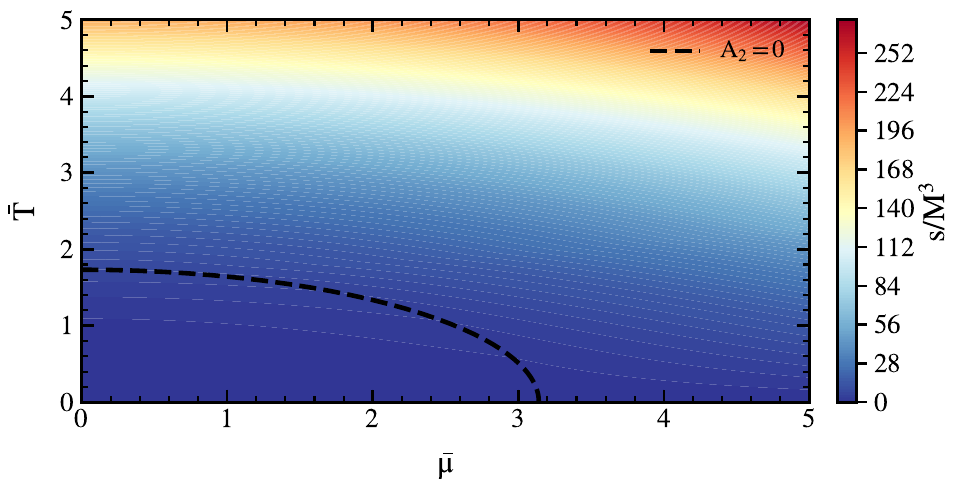}
\includegraphics[height = 7cm, width = 9cm]{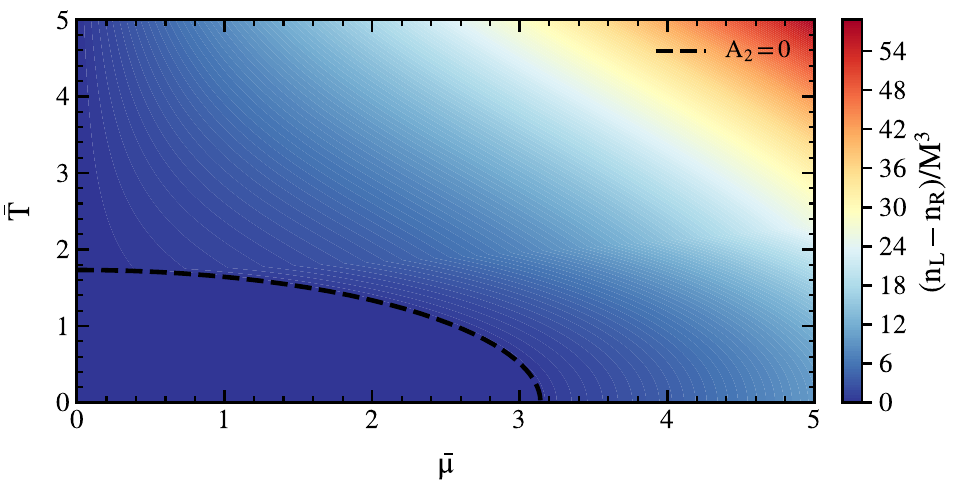}
\end{center}
\caption{Plot of the dimensionless entropy density $s/M^{3}$ and $\frac{n_{L} - n_{R}}{M^{3}}$ as 
functions of $\bar{\mu}$ and $\bar{T}$.}
\label{FIG.7}
\end{figure}
\begin{figure}
\begin{center}
\includegraphics[height = 7cm, width = 9cm]{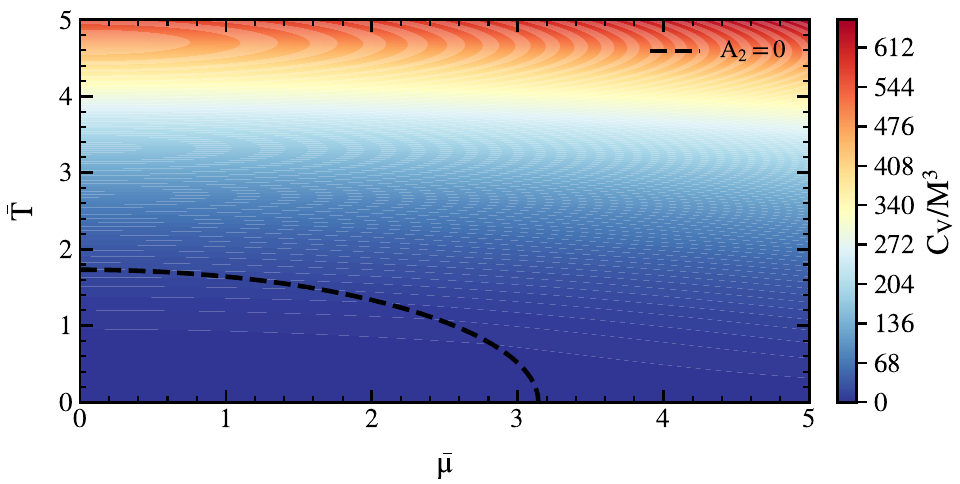}
\end{center}
\caption{Plot of $\frac{C_{v}}{m_{\omega}^{3}}$ as a function of $\bar{\mu}$ and $\bar{T}$ for negative
mass squared theory.}
\label{FIG.8}
\end{figure}
\begin{figure}
\begin{center}
\includegraphics[height = 7cm, width = 9cm]{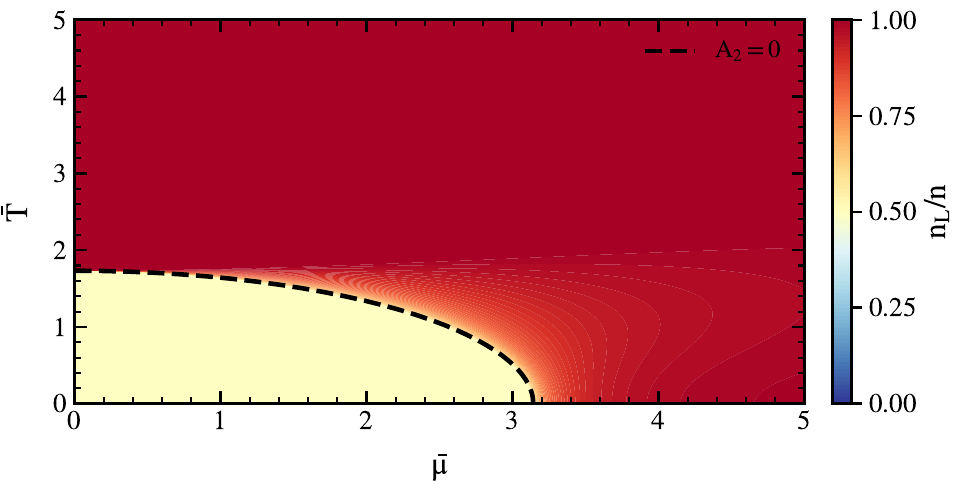}
\includegraphics[height = 7cm, width = 9cm]{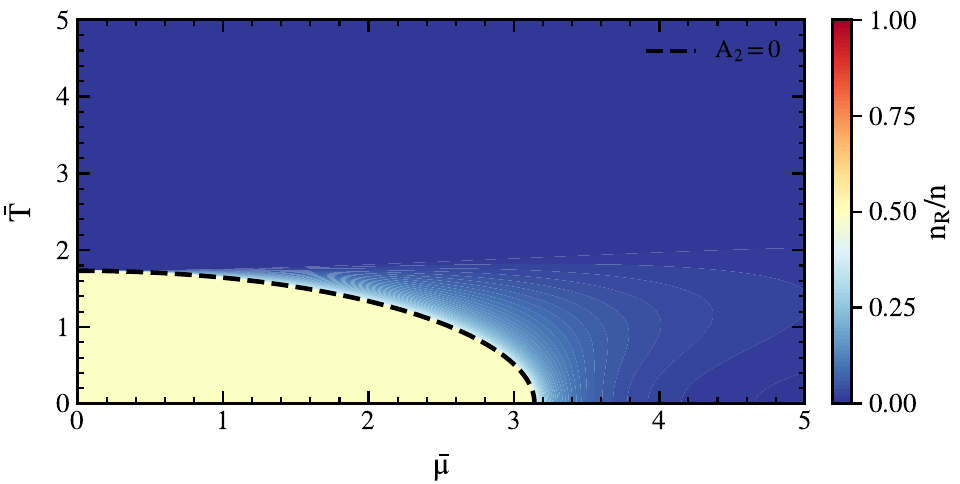}
\end{center}
\caption{Plots of $\frac{n_{L, R}}{n}$ as a function of $\bar{\mu}$ and $\bar{T}$ for negative
mass squared theory.}
\label{FIG.9}
\end{figure}

Now we look at the thermodynamical consistency relations in obtaining this phase of matter.
We consider the positive vector mass-squared theory, with $m_\omega^2 > 0$, and introduce the 
dimensionless quantities
\begin{equation}
\bar{\mu}=\frac{\mu}{m_\omega}, \qquad \bar{T}=\frac{T}{m_\omega}, \qquad
q=\frac{g_\omega\bar{\omega}}{m_\omega}.
\label{eq:dimensionless_variables}
\end{equation}
The effective chemical potentials associated with the two chiral sectors are
\begin{equation}
\bar{\mu}_R=\bar{\mu}-q, \qquad \bar{\mu}_L=\bar{\mu}+q.
\label{eq:effective_chiral_mu}
\end{equation}
The chiral number densities are obtained from
\begin{equation}
\begin{split}
\bar{n}_R &= \frac{1}{2}\left(\bar{\mu}_R^3+\pi^2\bar{T}^2\bar{\mu}_R\right), \qquad 
\bar{n}_L = \frac{1}{2}\left(\bar{\mu}_L^3+\pi^2\bar{T}^2\bar{\mu}_L\right),
\end{split}
\label{eq:chiral_densities}
\end{equation}
where $\bar{n}_{R,L}=n_{R,L}/m_\omega^3$. For nonnegative temperature, these expressions are 
nonnegative provided that the corresponding effective chemical potentials are nonnegative.
We therefore impose the physical-domain conditions $\bar{\mu}_R\geq 0, \ \bar{\mu}_L\geq 0$.
For $\bar{\mu}\geq 0$ and $q\geq 0$, the second condition is automatically satisfied. Consequently, 
the physical parameter domain is determined by $\bar{\mu}\geq q$. Only points lying within 
this domain are retained when evaluating the chiral densities and their associated thermodynamic 
observables.

For arbitrary positive $g_\omega$, the dimensionless pressure can be expressed as
\begin{equation}
\frac{P}{m_\omega^4} = P_0 + Aq^2 + Cq^4,
\label{eq:pressure_polynomial}
\end{equation}
where
\begin{equation}
P_0 = \frac{\bar{\mu}^4}{12\pi^2} + \frac{\bar{\mu}^2\bar{T}^2}{6} + \frac{7\pi^2\bar{T}^4}{180},
\label{eq:P0}
\end{equation}
and
\begin{equation}
A = \frac{1}{2g_\omega^2} + \frac{\bar{\mu}^2}{2\pi^2} + \frac{\bar{T}^2}{6},
\qquad
C = \frac{1}{12\pi^2}-\frac{\zeta}{24}.
\label{eq:AC_coefficients}
\end{equation}
The pressure is bounded from above as a function of the order parameter provided that
$\zeta>\frac{2}{\pi^2}$. Under this condition, the nonzero stationary point is the
global maximum of the pressure. The equilibrium order parameter is therefore
\begin{equation}
q_{\rm eq}^2 = \frac{12}{\zeta-2/\pi^2}\left[\frac{1}{2g_\omega^2} + \frac{\bar{\mu}^2}{2\pi^2}
+ \frac{\bar{T}^2}{6}\right].
\label{eq:equilibrium_q}
\end{equation}
We select the positive branch, $q_{\rm eq}>0$, without loss of generality. The corresponding 
dimensional vector mean field is $\bar{\omega}_{\rm eq} = \frac{m_\omega}{g_\omega}q_{\rm eq}$.
At vanishing chemical potential and temperature, the order parameter remains nonzero:
\begin{equation}
q_{\rm eq}(0,0) = \sqrt{\frac{6}{g_\omega^2(\zeta-2/\pi^2)}}.
\label{eq:q_origin}
\end{equation}
Thus, the nonzero equilibrium solution retains spontaneous symmetry breaking at the origin.

The physical-domain condition can be written explicitly as
\begin{equation}
\bar{\mu}^2 \geq \frac{12}{\zeta - 2/\pi^2}\left[\frac{1}{2g_\omega^2} + \frac{\bar{\mu}^2}{2\pi^2}
+ \frac{\bar{T}^2}{6}\right],
\label{eq:explicit_physical_condition}
\end{equation}
where we have used $\bar{\mu}\geq0$. This condition demonstrates that the choice of $g_\omega$
affects the region in which both chiral sectors have nonnegative effective chemical potentials. 
In particular, increasing $g_\omega$ decreases the contribution $1/(2g_\omega^2)$ in 
Eq.~\eqref{eq:equilibrium_q}, thereby reducing the equilibrium value of $q$. For the numerical 
analysis in case of positive mass squared, we choose $g_\omega=10, \ \zeta = 25$. This choice 
satisfies the stability condition $\zeta>2/\pi^2$ and reduces the contribution of the vector-mass 
term to the equilibrium order parameter. Nevertheless, the physical-domain condition is not necessarily
satisfied throughout the entire $(\bar{\mu},\bar{T})$ plane. In particular, increasing the temperature 
increases the equilibrium value of $q$. Therefore, a portion of the parameter space can fail to 
satisfy $\bar{\mu}\geq q_{\rm eq}$, even for a relatively large vector coupling. We consequently 
restrict the evaluation of the two-chirality thermodynamic observables to the domain satisfying 
the above equation. Points outside this domain are excluded from the corresponding color plots 
and are represented by undefined numerical values. This procedure preserves the original analytical 
expressions wherever both chiral sectors are retained.

\section{Fluctuations around vacuum}
\begin{figure}
\begin{center}
\includegraphics[height = 7cm, width = 12cm]{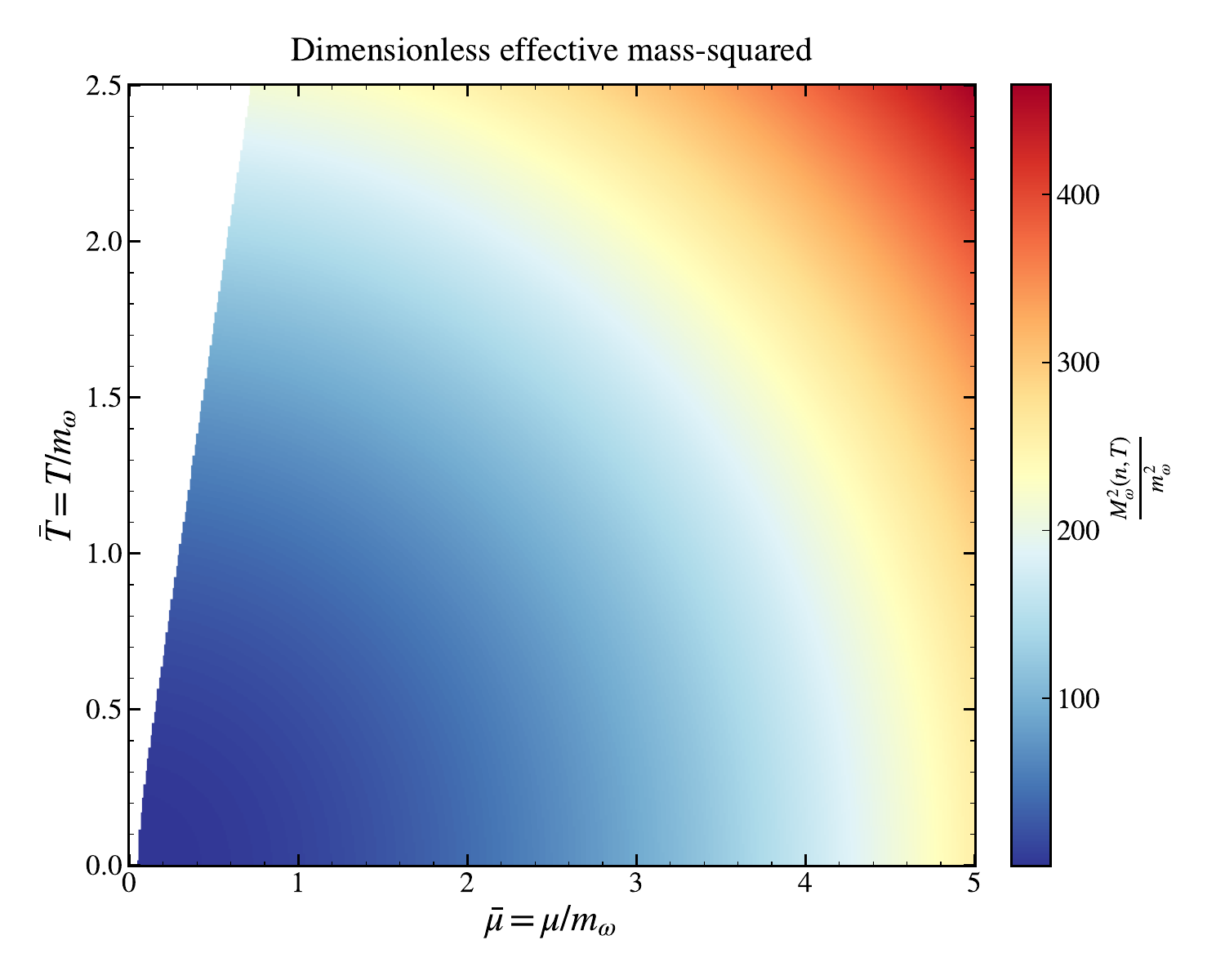}
\includegraphics[height = 7cm, width = 12cm]{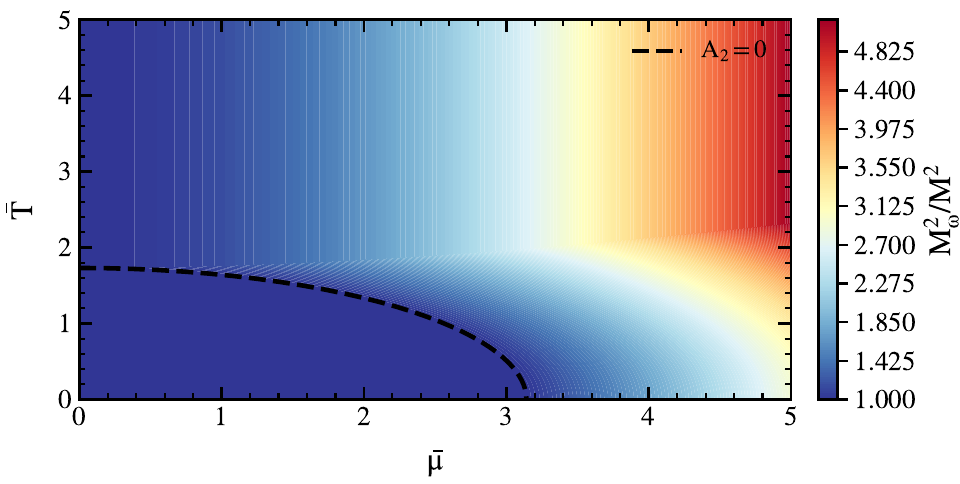}
\end{center}
\caption{Plot of the dimensionless quantity $\frac{M_{\omega}^{2}}{m_{\omega}^{2}}$ for positive mass
squared theory and $\frac{M_{\omega}^{2}}{M^{2}}$ for negative mass squared theory as a function of 
$\bar{\mu}$ and $\bar{T}$.}
\label{FIG.3}
\end{figure}

In this section, we consider the phenomenon of vector condensation. Considering $\omega_{\mu} \rightarrow\bar{\omega}\delta_{\mu}^{0} + \omega_{\mu}$ where $\omega_{\mu}$ is the fluctuation around the 
axial-symmetry broken vacuum configuration, the Lagrangian density of the theory can be expressed as
\begin{equation}\label{Eq. 36}
\begin{split}
\mathcal{L} & = \bar{\psi}i\slashed{\partial}\psi - g_{\omega}\omega_{\mu}\bar{\psi}\gamma^{\mu}\gamma_{5}\psi - \frac{1}{4}\omega_{\mu\nu}\omega^{\mu\nu} - \frac{1}{2}M_{\omega}^{2}(n, T)\omega_{\mu}\omega^{\mu} - \frac{\zeta g_{\omega}^{4}}{24}(\omega_{\mu}\omega^{\mu})^{2}, 
\end{split}
\end{equation}
where $M_{\omega}^{2}(n, T) = \frac{\zeta g_{\omega}^{4}}{6}\bar{\omega}^{2} - m_{\omega}^{2}$ which is positive 
for axial symmetry broken phase. This shows the effective potential
\begin{equation}\label{Eq. 37}
V(\phi) = \frac{1}{2}M_{\omega}^{2}(n, T)\phi + \frac{\zeta g_{\omega}^{4}}{24}\phi^{2}
\end{equation}
is stable where $\phi = \omega_{\mu}\omega^{\mu}$. However, in the absence of spontaneous axial 
symmetry breaking, $M_{\omega}^{2}$ reduces to $- m_{\omega}^{2}$ and the trivial vacuum $\phi = 0$ is unstable and it spontaneously goes through vacuum condensation in which
\begin{equation}\label{Eq. 38}
\langle\phi\rangle = \frac{6m_{\omega}^{2}}{\zeta g_{\omega}^{4}},
\end{equation}
$\phi = (\omega^{0})^{2} - \vec{\omega}^{2}$ gains a non-zero vacuum expectation value, given above. 
This phenomenon is known as vector condensation. In this phase, Lorentz symmetry is broken as the vector $\omega_{\mu}$ chooses a preferred time-like direction if $M_{\omega}^{2}(n, T) < 0$ or else it chooses 
a space-like direction for $M_{\omega}^{2}(n, T) > 0$. Even if the axial symmetry is broken spontaneously, 
vector condensation phase can co-exist such that $\langle\phi\rangle = - \frac{6M_{\omega}^{2}(n, T)}{\zeta g_{\omega}^{4}}$. The function $\frac{M_{\omega}^{2}}{m_{\omega}^{2}}$ as a function of $\bar{\mu}$ and 
$\bar{T}$ is plotted in Fig. \ref{FIG.3}. (All the numerical plots for negative mass square are made for 
$g_{\omega} = 1$ and $\zeta = 1$. The black dotted curve in all of the associated plots denote the plot
of critical temperature as a function of chemical potential.)

\section{Origin of axial symmetry breaking}

In this section, we discuss about the origin of the spontaneous axial symmetry breaking
which also breaks the parity invariance in equilibrium following Fujikawa's approach 
\cite{PhysRevLett.42.1195, PhysRevD.22.1499}. Let us consider the following functional 
integral formulation of generating functional
\begin{equation}
\begin{split}
\mathcal{Z} & = \mathcal{N}\int\mathcal{D}\bar{\psi}\mathcal{D}\psi \ e^{iS}\\
S & = \int d^{4}x \ \left(\bar{\psi}i\slashed{D}\psi - \frac{1}{4}\omega_{\mu\nu}
\omega^{\mu\nu} + \frac{1}{2}m_{\omega}^{2}\omega_{\mu}\omega^{\mu}\right),
\end{split}
\end{equation}
where $\{\gamma^{\mu}, \gamma^{\nu}\} = 2\eta^{\mu\nu}\mathbf{1}, \ \{\gamma^{\mu}, \gamma_{5}\} 
= 0, \ \gamma_{5}^{\dagger} = \gamma_{5}, \ \text{Tr}\gamma_{5}\gamma^{\mu}\gamma^{\nu}\gamma^{\rho}\gamma^{\sigma} = 4i\epsilon^{\mu\nu\rho\sigma}$, and $D_{\mu} = \partial_{\mu} + ig_{\omega}
\omega_{\mu}\gamma_{5}$.  The operator $\slashed{D}$ is anti-Hermitian, and has orthonormal eigenfunctions $\phi_{n}(x)$ such that $\slashed{D}\phi_{n} = i\lambda_{n}\phi_{n}, \ \slashed{D}\gamma_{5}\phi_{n} = - i\lambda_{n}\gamma_{5}\phi_{n}$, where $\lambda_{n}\in\mathbb{R}$. We can 
use these eigenstates as a basis for expanding $\psi$ and $\bar{\psi}$ in the path integral
\begin{equation}
\psi(x) = \sum_{n}a_{n}\phi_{n}(x), \ \bar{\psi}(x) = \sum_{n}\phi_{n}^{\dagger}(x)\bar{b}_{n},
\end{equation}
where the $a_{n}, \ \bar{b}_{n}$ are Grassmann numbers. The path integral measure is then
\begin{equation}
d\bar{\psi}d\psi = \prod_{n, m}d\bar{b}_{m} \ da_{n}.
\end{equation}
Under a change of variables corresponding to an $x$-dependent chiral rotation:
\begin{equation}
\psi(x) \rightarrow \psi'(x) = e^{i\alpha(x)\gamma_{5}}\psi(x), \ \bar{\psi}(x) \rightarrow
\bar{\psi}'(x) = \bar{\psi}(x)e^{i\alpha(x)\gamma_{5}}.
\end{equation}
We want to derive the Ward identity following from $\frac{\delta\mathcal{Z}}{\delta
\alpha(x)}\Big|_{\alpha = 0} = 0$. The `classical' contribution comes from the change in 
the action,
\begin{equation}
S \rightarrow S - \int d^{4}x \ \partial_{\mu}\alpha(x) \ \bar{\psi}\gamma^{\mu}\gamma_{5}
\psi.
\end{equation}
The `anomalous' part arises from the Jacobian that arises from the path integral measure, 
which we need to compute. We write
\begin{equation}
\psi' = \sum_{n}a_{n}'\phi_{n} = \sum_{m, n}a_{m}C_{mn}\phi_{n}, \ \bar{\psi}' = \sum_{m, n}
\phi_{m}^{\dagger}C_{mn}\bar{b}_{n},
\end{equation}
where
\begin{equation}
C_{mn} = \int d^{4}x \ \phi_{m}^{\dagger}e^{i\alpha\gamma_{5}}\phi_{n}.
\end{equation}
Since $da_{m} = \frac{\partial}{\partial a_{m}}$, we find
\begin{equation}
d\bar{\psi}'d\psi' = d\bar{\psi}d\psi \ \text{det}C^{-2} = d\bar{\psi}d\psi \ e^{- 2\text{Tr}
\log C}.
\end{equation}
In order to compute the variation we want, we will only compute the logarithm to linear order 
in $\alpha$,
\begin{equation}
\begin{split}
- 2\text{Tr}\log C & \simeq - 2i\text{Tr}\alpha(x)\gamma_{5} \equiv - 2i\int d^{4}x \ \alpha(x)
\mathcal{A}(x)\\
\mathcal{A}(x) & = \sum_{n}\phi_{n}^{\dagger}(x)\gamma_{5}\phi_{n}(x).
\end{split}
\end{equation}
In order to make $\mathcal{A}(x)$ mathematically well-defined, we need to regulate it. Fujikawa 
\cite{PhysRevLett.42.1195, PhysRevD.22.1499}
chooses to regulate the sum by inserting a factor $e^{\frac{\lambda_{n}^{2}}{M^{2}}}$, and 
subsequently taking the $M\rightarrow\infty$ limit. This is a good choice of regulator since it 
is gauge invariant. Thus we have
\begin{equation}
\mathcal{A}(x) = \lim_{M\rightarrow\infty}\bra{x}\gamma_{5}e^{-\frac{\slashed{D}^{2}}{M^{2}}}
\ket{x}.
\end{equation}
We expand this in powers of the gauge field, so we write $\slashed{D}^{2} = \slashed{\partial}^{2} 
+ (\slashed{D}^{2} - \slashed{\partial}^{2})$, where the last term is $\mathcal{O}(\omega_{\mu})$. 
Now we are going to use the Baker-Campbell-Hausdorff theorem
\begin{equation}
e^{X}e^{Y} = e^{X + Y + \frac{1}{2}[X, Y] + \frac{1}{12}([X, [X, Y]] + [Y, [Y, X]]) + \ldots},
\end{equation}
setting $X = \frac{\slashed{\partial}^{2}}{M^{2}} = \frac{\partial^{2}}{M^{2}}$ and
\begin{equation}
\begin{split}
-Y & = \frac{\slashed{D}^{2}}{M^{2}} = \frac{\gamma^{\mu}\gamma^{\nu}(\partial_{\mu}
 - ig_{\omega}\omega_{\mu}\gamma_{5})(\partial_{\nu} + ig_{\omega}\omega_{\nu}\gamma_{5}
)}{M^{2}}\\
 & = \frac{(\partial_{\mu} - ig_{\omega}\omega_{\mu}\gamma_{5})(\partial^{\mu} + ig_{\omega}
 \omega^{\mu}\gamma_{5})}{M^{2}}\\
 & + \frac{\frac{1}{2}\gamma^{\mu}\gamma^{\nu}[\partial_{\mu} - ig_{\omega}
 \omega_{\mu}\gamma_{5}, \partial_{\nu} + ig_{\omega}\omega_{\nu}\gamma_{5}]}{M^{2}}\\
 & = \frac{\partial^{2} + ig_{\omega}\partial.\omega \gamma_{5} + g_{\omega}^{2}\omega_{\mu}
 \omega^{\mu}}{M^{2}} + \frac{\frac{i}{2}\gamma^{\mu}\gamma^{\nu}g_{\omega}(\partial_{\mu}\omega_{\nu} 
 + \partial_{\nu}\omega_{\mu})\gamma_{5}}{M^{2}}\\
 & = \frac{\partial^{2} + 2ig_{\omega}\partial.\omega \gamma_{5} + g_{\omega}^{2}\omega_{\mu}
 \omega^{\mu}}{M^{2}}.
\end{split}
\end{equation}
Then, considering $e^{-\frac{\slashed{D}^{2}}{M^{2}}} = e^{-\frac{\partial^{2}}{M^{2}}}e^{X + Y 
+ \frac{1}{2}[X, Y]}$, we have the following relation
\begin{equation}
\begin{split}
e^{-\frac{\slashed{D}^{2}}{M^{2}}} & = e^{-\frac{\partial^{2}}{M^{2}}}\Bigg[1 - \frac{2ig_{\omega}
\partial.\omega \gamma_{5}  + g_{\omega}^{2}\omega_{\mu}\omega^{\mu}}{M^{2}} + \Big[\frac{1}{M^{4}}
[- \partial^{2}, \slashed{D}^{2}]\\
 & + \frac{1}{2}\left(\frac{2ig_{\omega}\partial.\omega \gamma_{5} 
 + g_{\omega}^{2}\omega_{\mu}\omega^{\mu}}{M^{2}}\right)^{2}\Big] + \mathcal{O}\left(\frac{1}{M^{6}}\right)\Bigg].
\end{split}
\end{equation}
We may note that
\begin{equation}
\bra{x}e^{\frac{-\partial^{2}}{M^{2}}}\mathcal{O}\ket{x} = \int\frac{d^{4}k}{(2\pi)^{4}}
\int d^{4}y \ \bra{x}e^{-\frac{\partial^{2}}{M^{2}}}\ket{k}\braket{k|y}\bra{y}\mathcal{O}\ket{x}
\end{equation}
The integral over $k$ has mass dimensions $4$ and hence can only grow as fast as $M^{4}$ in the 
large $M$ limit; therefore, from the $\bra{y}\mathcal{O}\ket{x}$, we only consider terms falling 
off no faster than $\frac{1}{M^{4}}$. In order to compute $\mathcal{A}(x)$, we only pick out from 
$\mathcal{O}$ terms which do not vanish when traced over Dirac indices with $\gamma_{5}$. These two considerations greatly simplify our task, and we obtain
\begin{equation}
\begin{split}
\mathcal{A}(x) & = 2ig_{\omega}^{3}\frac{1}{M^{4}}\lim_{M\rightarrow\infty}\text{tr}[\gamma_{5}^{2}]
\int d^{4}y \ \bra{y}\partial.\omega \omega_{\mu}\omega^{\mu}\ket{x}\\
 & \times \int\frac{d^{4}k}{(2\pi)^{4}}e^{\frac{k^{2}}{M^{2}}}e^{ik.(x - y)}\\
 & = \frac{8g_{\omega}^{3}}{M^{4}}\partial.\omega \omega_{\mu}\omega^{\mu}\int\frac{d^{4}k_{E}}
 {(2\pi)^{4}}e^{-\frac{k_{E}^{2}}{M^{2}}} = \frac{g_{\omega}^{3}}{\pi^{2}}\partial.\omega 
 \omega_{\mu}\omega^{\mu}.
\end{split}
\end{equation}
This gives the following version of the Ward identity 
\begin{equation}
\partial_{\mu}\langle\bar{\psi}\gamma^{\mu}\gamma_{5}\psi\rangle = \frac{2g_{\omega}^{3}}{\pi^{2}}\partial_{\mu}\omega^{\mu} \omega_{\nu}\omega^{\nu}.
\end{equation}
This shows
\begin{equation}
N_{R} - N_{L} = \int d^{4}x \ \partial_{\mu}\langle\bar{\psi}\gamma^{\mu}\gamma_{5}\psi\rangle
= \frac{2g_{\omega}^{3}}{\pi^{2}} \int d^{4}x \ \partial_{\mu}\omega^{\mu} \omega_{\nu}\omega^{\nu}.
\end{equation}
Considering $\omega^{0} \neq 0$, the integral expression on \textit{r.h.s} of the above equation 
reduces to the following form
\begin{equation}
N_{R} - N_{L} = \frac{2g_{\omega}^{3}}{3\pi^{2}}\int_{\Sigma}(\omega^{0})^{3}d^{3}x,
\end{equation}
where $\Sigma$ is the spatial hypersurface. This shows the origin of the axial-symmetry breaking
which also breaks parity symmetry in thermal equilibrium without any spatial variation of the order
parameter $\langle\omega^{0}\rangle$.

\section{Discussion}
In order to show that this model is similar to NJL model in certain aspect, we begin with the 
scalar-pseudoscalar four-fermion structure,
\begin{equation}
\mathcal{O}_{SP} \equiv (\bar{\psi}\psi)^{2} - (\bar{\psi}\gamma_{5}\psi)^{2}.
\end{equation}
Using the completeness relation of the Dirac algebra and applying standard Fierz identities in four dimensions, one obtains \cite{PhysRev.122.345}
\begin{equation}\label{fierz-id}
\begin{split}
(\bar{\psi}\psi)^{2} & - (\bar{\psi}\gamma_{5}\psi)^{2}
 = -\tfrac{1}{2}\Big[(\bar{\psi}\gamma^{\mu}\psi)(\bar{\psi}\gamma_{\mu}\psi)
-(\bar{\psi}\gamma^{\mu}\gamma_{5}\psi)(\bar{\psi}\gamma_{\mu}\gamma_{5}\psi)\Big].
\end{split}
\end{equation}
Defining the observables $\mathcal{O}_{V}\equiv (\bar{\psi}\gamma^{\mu}\psi)
(\bar{\psi}\gamma_{\mu}\psi), \ \mathcal{O}_{A}\equiv (\bar{\psi}\gamma^{\mu}\gamma_{5}\psi)
(\bar{\psi}\gamma_{\mu}\gamma_{5}\psi)$, the identity (\ref{fierz-id}) compactly reads 
$\mathcal{O}_{SP} = -\tfrac{1}{2}\left(\mathcal{O}_{V} - \mathcal{O}_{A}\right)$. Consequently, 
the NJL interaction can be written equivalently as
\begin{equation}
-\lambda\big[(\bar{\psi}\psi)^{2} - (\bar{\psi}\gamma_{5}\psi)^{2}\big]
= +\frac{\lambda}{2}\big[(\bar{\psi}\gamma^{\mu}\psi)^{2} - (\bar{\psi}\gamma^{\mu}\gamma_{5}\psi)^{2}\big].
\end{equation}
Now we consider the following action
\begin{equation}
\begin{split}
S' &= \int d^{4}x\ \Big[-\tfrac{1}{4}F_{\mu\nu}F^{\mu\nu}
-\tfrac{1}{4}\omega_{\mu\nu}\omega^{\mu\nu}
+\bar{\psi}i\slashed{\partial}\psi
+\tfrac{1}{2}m_{A}^{2}A_{\mu}A^{\mu}
\\
&\qquad\qquad +\tfrac{1}{2}m_{\omega}^{2}\omega_{\mu}\omega^{\mu} 
-g_{A}A_{\mu}\bar{\psi}\gamma^{\mu}\psi
-g_{\omega}\omega_{\mu}\bar{\psi}\gamma^{\mu}\gamma_{5}\psi\Big],
\end{split}
\end{equation}
with vector and axial-vector field strengths $F_{\mu\nu}=\partial_{\mu}A_{\nu}-\partial_{\nu}
A_{\mu}, \ \omega_{\mu\nu}=\partial_{\mu}\omega_{\nu}-\partial_{\nu}\omega_{\mu}$.
Integrating out $A_{\mu}$ and $\omega_{\mu}$, which appear quadratically, yields the following 
non-local effective action
\begin{equation}
\begin{split}
S'_{\text{eff}} & [\psi]
 = \int d^{4}x\,\bar{\psi}i\slashed{\partial}\psi
 -\frac{g_{A}^{2}}{2}\int d^{4}x\,d^{4}y
\bar{\psi}(x)\gamma_{\mu}\psi(x)
\mathcal{G}_{A}^{\mu\nu}(x-y)
\bar{\psi}(y)\gamma_{\nu}\psi(y)\\
 & -\frac{g_{\omega}^{2}}{2}\int d^{4}x\,d^{4}y
\bar{\psi}(x)\gamma_{\mu}\gamma_{5}\psi(x)
\mathcal{G}_{\omega}^{\mu\nu}(x-y)
\bar{\psi}(y)\gamma_{\nu}\gamma_{5}\psi(y).
\end{split}
\end{equation}
In Feynman gauge, the propagators are expressed as
\begin{equation}
\mathcal{G}_{A}^{\mu\nu}(k)=-\frac{\eta^{\mu\nu}}{k^{2}-m_{A}^{2}+i0^{+}}, \ 
\mathcal{G}_{\omega}^{\mu\nu}(k)=-\frac{\eta^{\mu\nu}}{k^{2}-m_{\omega}^{2}+i0^{+}},
\end{equation}
and their Fourier transforms yield
\begin{equation}
\begin{split}
\mathcal{G}_{A}^{\mu\nu}(x-y) & = -\int\!\frac{d^{4}k}{(2\pi)^{4}}
\frac{\eta^{\mu\nu} e^{ik\cdot(x-y)}}{k^{2}-m_{A}^{2}}, \ \mathcal{G}_{\omega}^{\mu\nu}(x-y) 
= -\int\!\frac{d^{4}k}{(2\pi)^{4}}
\frac{\eta^{\mu\nu} e^{ik\cdot(x-y)}}{k^{2}-m_{\omega}^{2}}.
\end{split}
\end{equation}
In the case of low-energy effective field theories, we may restrict $k^{2}\ll m^{2}$, 
expand
\begin{equation}
\frac{1}{k^{2}-m^{2}} = -\frac{1}{m^{2}}\left(1 + \frac{k^{2}}{m^{2}} + \mathcal{O}\!\left(\frac{k^{4}}{m^{4}}\right)\right).
\end{equation}
Thus, the propagator reduces to
\begin{equation}
\mathcal{G}^{\mu\nu}(x-y) \simeq \frac{\eta^{\mu\nu}}{m^{2}}\delta^{(4)}(x-y) + \mathcal{O}\!\left(\frac{\Box}{m^{4}}\right).
\end{equation}
Keeping only the leading local term gives rise to the following action
\begin{equation}
\begin{split}
S'_{\text{eff,local}} & = \int d^{4}x\ \Bigg[\bar{\psi}i\slashed{\partial}\psi
 -\frac{g_{A}^{2}}{2m_{A}^{2}}(\bar{\psi}\gamma_{\mu}\psi)(\bar{\psi}\gamma^{\mu}\psi)
 -\frac{g_{\omega}^{2}}{2m_{\omega}^{2}}(\bar{\psi}\gamma_{\mu}\gamma_{5}\psi)(\bar{\psi}
 \gamma^{\mu}\gamma_{5}\psi)\Bigg].
\end{split}
\end{equation}
Using Eq.~\eqref{fierz-id}, the effective four-fermion Lagrangian can be decomposed as
\begin{equation}
\mathcal{L}_{\text{4f,local}}
= -\frac{g_{A}^{2}}{2m_{A}^{2}}\,\mathcal{O}_{V}
-\frac{g_{\omega}^{2}}{2m_{\omega}^{2}}\,\mathcal{O}_{A},
\end{equation}
which can be rewritten as
\begin{equation}
\begin{split}
\mathcal{L}_{\text{4f,local}} & = \left(\frac{g_{A}^{2}}{2m_{A}^{2}}-\frac{g_{\omega}^{2}}{2m_{\omega}^{2}}\right)\mathcal{O}_{SP} -\frac{1}{2}\left(\frac{g_{A}^{2}}{2m_{A}^{2}}+\frac{g_{\omega}^{2}}{2m_{\omega}^{2}}\right)(\mathcal{O}_{V}+\mathcal{O}_{A}).
\end{split}
\end{equation}
%
%Therefore, the effective NJL coupling is identified as
%
%\begin{equation}
%\lambda_{\text{eff}}
%= -\frac{1}{2}\left(\frac{g_{A}^{2}}{2m_{A}^{2}}-\frac{g_{\omega}^{2}}{2m_{\omega}^{2}}
%\right).
%\end{equation}
%
For $m_{A} \gg m_{\omega}$, the vector channel is suppressed, leaving $\mathcal{L}_{\text{4f,local}} \simeq -\frac{g_{\omega}^{2}}{2m_{\omega}^{2}}\,\mathcal{O}_{A}$, which can also be obtained from 
our model described by the action in (\ref{Eq. 1}). This demonstrates explicitly how our model can 
lead to NJL model in certain domain. This observation suggests that, even though Quantum 
Chromodynamics at high energies does not support parity-violating ground states, effective field 
theories in the low-energy regime can admit phases in which parity is spontaneously broken. 
%Such phases may thus emerge dynamically, depending on the interplay between the effective couplings 
%of vector and axial-vector channels.

%Beyond theoretical considerations, these results carry potential relevance for astrophysical environments. In particular, core-collapse supernovae and the subsequent formation of neutron 
%stars provide a natural setting where parity violation may play a significant role. It is shown 
%that the parity and charge-conjugation violation in the weak interaction lead to asymmetries 
%in neutrino emission. This asymmetry can alter the proton-to-neutron ratio in the neutrino-driven 
%wind above the proto-neutron star \cite{Horowitz:2004pc}.
%

In conclusion, this study presents a comprehensive analysis of a relativistic, massless fermionic system at finite temperature and density, interacting with a pseudo-vector meson field, within the framework of relativistic mean-field theory \cite{ring1996relativistic, gambhir1990relativistic, sugahara1994relativistic, mueller1996relativistic, pannert1987relativistic, lalazissis1997new}. The results demonstrate the spontaneous breaking of axial symmetry above a critical temperature, which is shown to be dependent on the coupling constants $g_{\omega}, m_{\omega}, \zeta$, and the chemical potential $\mu$. Furthermore, the computation of key thermodynamic observables -- such as pressure, energy density, entropy density, and the specific heat capacity -- reveals the occurrence of a second-order phase transition \cite{scavenius2001first, scavenius2001chiral, fukugita1987numerical, karsch1987first} in proximity to this critical temperature. Notably, the emergence of vector condensation, indicative of spontaneous Lorentz symmetry breaking, is identified as a consequence of the system selecting a preferred direction for the pseudo-vector field. Overall, this model contributes a simplified yet insightful framework within quantum hadrodynamics for understanding phase transitions in relativistic nuclear matter, with potential relevance to the internal composition of neutron stars. 

\section{Acknowledgement}
SM wants to thank IISER Tirupati for supporting this work through a post-doctoral fellowship.

\bibliographystyle{unsrt}
\bibliography{draft.bbl}

\end{document}